\documentclass[11pt,oneside]{article}
\usepackage[comma]{natbib}
\usepackage{anysize}
\usepackage{xcolor}
\usepackage{amsmath,amssymb,amsthm,amsfonts,amsopn,bm,latexsym,mathrsfs,scalerel}
\usepackage{verbatim,graphicx}

\usepackage[english]{babel}
\usepackage{enumitem}
\usepackage{booktabs}

\usepackage[utf8]{inputenc}
\usepackage[T1]{fontenc}

\usepackage{float}
\usepackage{multirow}
\usepackage{rotating}
\usepackage{array}
\usepackage{subcaption}
\usepackage[ruled]{algorithm2e}
\usepackage{tabularx}
\usepackage{caption}

\usepackage{comment}

\usepackage[top=3cm,bottom=3cm,right=3cm,left=3cm]{geometry}

\usepackage{titling}
\usepackage{url}

\DeclareFontFamily{U}{BOONDOX-calo}{\skewchar\font=45 }
\DeclareFontShape{U}{BOONDOX-calo}{m}{n}{
	<-> s*[1.05] BOONDOX-r-calo}{}
\DeclareFontShape{U}{BOONDOX-calo}{b}{n}{
	<-> s*[1.05] BOONDOX-b-calo}{}
\DeclareMathAlphabet{\mathcalboondox}{U}{BOONDOX-calo}{m}{n}
\SetMathAlphabet{\mathcalboondox}{bold}{U}{BOONDOX-calo}{b}{n}
\DeclareMathAlphabet{\mathbcalboondox}{U}{BOONDOX-calo}{b}{n}

\newcommand{\bA}{{\bf A}}
\newcommand{\bB}{{\bf B}}
\newcommand{\bH}{{\bf H}}
\newcommand{\be}{{\bm e}}

\newcommand{\bI}{{\bf I}}
\newcommand{\bK}{{\bf K}}
\newcommand{\bt}{{\bm t}}
\newcommand{\bs}{{\bm s}}
\newcommand{\bu}{{\bm u}}
\newcommand{\bx}{{\bm x}}
\newcommand{\by}{{\bm y}}
\newcommand{\bz}{{\bm z}}
\newcommand{\bX}{{\bf X}}
\newcommand{\bZ}{{\bf Z}}
\newcommand{\bmu}{{\bm \mu}}
\newcommand{\bxi}{{\bm \xi}}

\newcommand{\bv}{{\bm v}}

\renewcommand{\S}{\bm{\mathcal S}}
\newcommand{\bSigma}{{\bm \Sigma}}

\newcommand{\D}{\mathsf{D}}
\newcommand{\diff}{\mathsf{d}}

\newcommand{\indi}[1]{\boldsymbol{1} \lbrace #1 \rbrace}
\renewcommand{\vec}{\operatorname{vec}}

\newcommand{\OF}{\mathrm{OF}}
\newcommand{\mat}[1]{\mathbf{#1}}
\newcommand{\bmoment}{\bm\zeta}

\DeclareMathOperator{\E}{\boldsymbol{\mathbb{E}}}

\DeclareMathOperator{\tr}{tr}

\DeclareMathOperator{\AMISE}{AMISE}

\DeclareMathOperator{\MISE}{MISE}

\def\Herm{\boldsymbol{\mathcal{H}}}

\theoremstyle{plain}
\newtheorem{theorem}{Theorem}
\newtheorem{lemma}{Lemma}

\title{Defying the curse of dimensionality with multivariate higher-order kernel smoothers}

\author{Jos\'e E. Chac\'on$^{1}$ and Tarn Duong$^{2}$}
\footnotetext[1]{Departamento de
Matem\'aticas, Universidad de Extremadura, E-06006 Badajoz, Spain. E-mail:
{\tt jechacon@unex.es}}
\footnotetext[2]{Paris, France. Email: {\tt tarn.duong@gmail.com}}

\begin{document}

\maketitle

\begin{abstract}
\noindent In nonparametric kernel smoothing, higher-order kernels allow for reduced bias compared to standard second-order kernels. We exploit this property to attenuate the `curse of dimensionality' in kernel smoothing. Specifically, we show
that a judicious choice of the kernel order, dependent on the data dimension, leads to a mean square convergence rate that does not deteriorate as the data dimension increases. The trade-off is a smoothness requirement that grows with the dimension, rather than structural assumptions such as sparsity, independence or a lower-dimensional representation.
Implementing this result for data analysis requires multivariate kernels of arbitrary order.
By employing a novel vectorized differential analysis framework, we derive recursive and closed-form expressions for a maximally general family of spherically symmetric multivariate kernels, with particular attention to the widely used Gaussian- and beta-based kernels, and we develop normal-mixture reference selectors of the bandwidth matrix. In numerical studies for kernel density estimation and mean shift clustering, we also demonstrate the finite-sample attenuation of the curse of dimensionality for higher-dimensional synthetic and experimental data.
\end{abstract}


\newpage

\section{Introduction}
Nonparametric kernel density estimation is most often employed with second-order kernels since the latter guarantee nonnegative estimate values and their concomitant interpretability. The trade-off is that the bias of these density estimates is constrained to remain relatively high. The consequences of this high bias worsen as the data dimension grows, because the variance increases due to the `empty space phenomenon' \citep{ST83}. This limits the applicability of kernel density estimators for higher-dimensional data samples, an effect also known as the `curse of dimensionality'.
Since the increase in the variance is mostly unavoidable in higher dimensions due to its intrinsic nature, a reasonable approach to compensate for this loss of accuracy is to target bias reduction. For density estimation, this bias reduction is most commonly facilitated by higher-order kernels. See \citet{JS97} and the references contained therein for a review of this and other bias reduction methods in the univariate context.

Higher-order kernels necessarily take negative values and these may lead to negative density estimates in sparse data regions, which lack the interpretability of nonnegative second-order kernel density estimates.
This has historically hindered their deployment, though it should be noted that in alternative settings, such as density derivative estimation, mode estimation, mean shift clustering, density ridge estimation or significant density curvature estimation, where no loss in interpretability results from negative estimate values, the use of higher-order kernels offers a promising avenue for higher-dimensional data analysis \citep{CD18}. Density derivative estimation can be considered to be a base case, in the sense that any knowledge acquired here can be adapted to the other settings. So it is the focus of our investigations.

Constructing families of higher-order kernels is a central problem in their development. The seminal article of \citet{JF93} extended the generalized jackknifing framework of \cite{SS77}, unifying many seemingly unrelated techniques for generating higher-order kernels, including optimal polynomial kernels \citep{Mu84}, double (or twicing) kernels \citep{SM79}, Gaussian-based kernels \citep{WS90}, and bias-corrected kernels  \citep{SS90}. Most of these results tend to focus on univariate kernels, and the literature on multivariate kernels remains scattered. While multivariate kernels may be constructed as products of univariate kernels, it is well known that product kernels are less efficient than their spherically symmetric counterparts; see
\citet[][Section 4.5]{WJ95}.
Therefore, one of the goals of this paper is to unify the rigorous construction of higher-order spherically symmetric kernels.

With these novel higher-order multivariate kernels, we establish that employing a $d$-variate kernel of order $2(d + 2s)$ to estimate the $s$th density derivative leads to the same asymptotic convergence rate as for the easier problem of estimation of a univariate density using a second-order kernel. That is, this convergence rate does not deteriorate as $d$ increases.
In addition to this asymptotic result, we show in a finite sample scenario that the equivalent sample sizes required to achieve a given accuracy of kernel estimators with the proposed higher-order kernels are noticeably smaller in comparison with the usual second-order kernels.
These are unexpected insights, since historically (a) the kernel order has been determined independently of the data dimension, and (b) the feasibility of kernel estimators has been limited to a data dimension of at most 5--6, based on the analysis of second-order kernels. Moreover, we demonstrate that these theoretical gains also carry over to practice, by exploring data-based density estimation and mean shift clustering tasks. Thus, the utilization of the proposed higher-order kernels greatly widens the scope of applicability of kernel estimators.

The rest of the paper is organized as follows. In Section~\ref{sec:hi-order}, we introduce higher-order kernel estimators.
In Section~\ref{sec:curse}, we show how higher-order kernels can be an effective tool for defying the curse of dimensionality in kernel estimation for finite samples of synthetic and experimental data. This motivates the need for a general theory for constructing multivariate higher-order kernels, which is developed in Section~\ref{sec:jack}.
In Section~\ref{sec:gaussian}, we provide closed-form expressions for higher-order kernel families based on the widely used beta and Gaussian kernels. Section~\ref{sec:nm_bandwidths} proposes bandwidth selectors based on reference distributions. A brief discussion in Section~\ref{sec:discussion} concludes the paper. The proofs of the theorems and the supporting lemmas are provided in the Supplementary Material.

\section{Higher-order kernel estimation} \label{sec:hi-order}

Given a $d$-variate random sample $\bX_1, \dots, \bX_n$, drawn from a common density $f$,
the kernel estimator of $f$ is
\begin{equation}\label{eq:kde}
\hat{f} (\bx;\bH) = n^{-1}\sum_{i=1}^n K_{\bH}(\bx - \bX_i).
\end{equation}
Here, $K\colon\mathbb R^d\to\mathbb R$ is a kernel (i.e., an integrable function with unit integral), the bandwidth $\bH$ is a $d\times d$ symmetric positive-definite matrix, and we employ the rescaling notation $K_\bH(\bx)=|\bH|^{-1/2}K(\bH^{-1/2}\bx)$, where $|\bH|$ denotes the determinant of $\bH$ and $\bH^{-1/2}$ stands for the inverse of its square root \citep[][Chapter 4]{WJ95}.

The expected value of the kernel density estimator is $\mathbb E\{\hat f(\bx;\bH)\}=\int_{\mathbb R^d}K_\bH(\bx-\by)f(\by)\,\diff\by=K_\bH*f(\bx)$, the convolution of the scaled kernel $K_\bH$ and the density $f$.
If the target density $f$ is $p$ times continuously
differentiable, then the bias of $\hat f(\bx;\bH)$ can be expressed via the following $p$th order Taylor series expansion:
\begin{align*}
	K_\bH*f(\bx)-f(\bx)&=\int_{\mathbb{R}^d} \{f(\bx-\bH^{1/2}\bz)-f(\bx)\}K(\bz) \, \diff\bz\\
	&=\sum_{j=1}^p\frac{(-1)^j}{j!}\int_{\mathbb{R}^d} \D^{\otimes j}f(\bx)^\top(\bH^{1/2}\bz)^{\otimes
		j} K(\bz) \,\diff\bz +o(\lVert\vec\bH\rVert^{p/2}) \\
&=\sum_{j=1}^p\frac{(-1)^j}{j!}\D^{\otimes j}f(\bx)^\top(\bH^{1/2})^{\otimes
	j}\int_{\mathbb{R}^d}\bz^{\otimes j}K(\bz)\,\diff\bz+o(\lVert\vec\bH\rVert^{p/2}),
\end{align*}
where $\vec \bH$ is the vectorized form of $\bH$ obtained by stacking
the columns of $\bH$ into a single vector of length $d^2$.
In the above, we have used the Taylor expansion with vectorized derivatives
$f(\bx+\boldsymbol h)=\sum_{j=0}^p\frac{1}{j!}\D^{\otimes j}f(\bx)^\top\boldsymbol h^{\otimes
j}+o(\|\boldsymbol h\|^p)$
for $\boldsymbol h\in\mathbb R^d$ \citep[p. 31]{CD18}.
Here, $\D = (\partial/\partial x_1,  \dots, \partial/\partial x_d)$ is the gradient operator, and the multivariate $p$th order derivative is the formal $p$-fold Kronecker product $\D^{\otimes p}$,
where we understand that $(\partial/\partial x_i) (\partial/\partial x_j) = (\partial/\partial x_j) (\partial/\partial x_i) = \partial^2/(\partial x_i \partial x_j)$
for all $1 \leq i,j \leq d$.  So we have $\D^{\otimes 0} \equiv 1$,
$\D^{\otimes 1} = \D$, $\D^{\otimes 2} = \D \otimes \D$ etc.

The usual motivation to employ higher-order kernels is for bias reduction in kernel smoothing, and the above Taylor expansion motivates defining the $j$th order vector moment of $K$ as
\begin{equation}
	\label{eq:vecmoment}
	\bmu_j(K) = \int_{\mathbb{R}^d} \bz^{\otimes j}K(\bz) \, \diff \bz\in\mathbb R^{d^j}.
\end{equation}
We say that $K$ is a kernel of order $k$ if $\mu_0(K)=1$,
$\bmu_j(K) = \boldsymbol0$ for $j=1,\dots, k-1$, the components of $\bz^{\otimes k}K(\bz)$ are absolutely integrable, and $\bmu_{k}(K)\neq\boldsymbol0$. For a $k$th order kernel $K$, with $k \leq p$,
the bias of $\hat{f} (\bx;\bH)$ is of order $\lVert \vec \bH \rVert^{k/2}$ and
\begin{align}
	K_\bH*f(\bx)-f(\bx)&=\frac{(-1)^k}{k!}\D^{\otimes k}f(\bx)^\top(\bH^{1/2})^{\otimes
		k} \bmu_{k}(K)+o(\lVert\vec\bH\rVert^{k/2}).\label{eq:biasf}
\end{align}
The advantage of using a vector moment \eqref{eq:vecmoment} is that it gives all the mixed moments of the kernel in a single expression via the $j$-fold Kronecker product $\bz^{\otimes j}$ in the integrand, thus allowing for compact expressions like \eqref{eq:biasf}. This contrasts with other definitions based on individual mixed moments of the  form  $\int_{\mathbb{R}^d}  z_1^{j_1} \cdots z_d^{j_d} K(\bz) \, \diff\bz$ \citep{Sc00} which become unwieldy for higher orders.

The generalization of the kernel estimator \eqref{eq:kde} to estimate the $s$th derivative of $f$ is
$$\D^{\otimes s} \hat{f} (\bx;\bH) = n^{-1}\sum_{i=1}^n \D^{\otimes s} K_{\bH}(\bx - \bX_i)$$
where $\D^{\otimes s} K_{\bH} (\bx) = |\bH|^{-1/2} (\bH^{-1/2})^{\otimes s}\D^{\otimes s} K(\bH^{-1/2}\bx)$ is the derivative of the scaled kernel.
This type of estimator was introduced in \cite{CDW11}, albeit with a second-order kernel, and is thoroughly investigated in \citet[Chapter~5]{CD18}.
Assuming that $K$ is a $k$th order kernel and $f$ is $s+k$ times continuously differentiable (with a bounded and square-integrable $(s+k)$th derivative), and using a Taylor expansion for vector-valued functions \citep[][Theorem 5 on p.~106]{CD18}, the bias of $\D^{\otimes s} \hat{f}(\bx;\bH)$ is
\begin{align*}
\mathbb E\{\D^{\otimes s} &\hat{f}(\bx;\bH)\}- \D^{\otimes s} f(\bx)\\
&= \int_{\mathbb{R}^d} K(\bz)\{ \D^{\otimes s} f(\bx-\bH^{1/2}\bz) -  \D^{\otimes s} f(\bx)\} \, \diff\bz\\
&= \sum_{j=1}^k\frac{(-1)^j}{j!}\int_{\mathbb{R}^d} K(\bz) \big\{ \bI_{d^s} \otimes (\bz^\top\bH^{1/2})^{\otimes j}\big\} \D^{\otimes s+j}f(\bx) \,\diff\bz +o(\lVert\vec\bH\rVert^{k/2}) \\
&= \frac{(-1)^k}{k!} \big[\bI_{d^s} \otimes  \big\{\bmu_{k}(K)^\top(\bH^{1/2})^{\otimes k} \big\}\big] \D^{\otimes s+k} f(\bx)+o(\lVert\vec\bH\rVert^{k/2}).
\end{align*}
This coincides with \eqref{eq:biasf} for $s=0$.
On the other hand, the calculations carried out by \cite{CDW11} show that the variance  of $\D^{\otimes s} \hat{f}(\bx;\bH)$ is
$$
n^{-1} |\bH|^{-1/2} (\bH^{-1/2})^{\otimes s} {\bf R} (\D^{\otimes s} K) (\bH^{-1/2})^{\otimes s} f(\bx)+ o(n^{-1} |\bH|^{-1/2} \lVert \vec \bH^{-1} \rVert^s),
$$
where  ${\bf R} ({\bm g})=\int_{\mathbb R^d}{\bm g}(\bx){\bm g}(\bx)^\top\, \diff\bx\in\mathcal M_{q\times q}$ for any vector-valued function ${\bm g}\colon\mathbb R^d\to\mathbb R^q$.

Combining these two expressions, we obtain an asymptotic approximation of the mean integrated squared error
$\MISE \{ \D^{\otimes s} \hat{f} (\cdot; \bH) \}  = \E \int_{\mathbb{R}^d} \lVert  \D^{\otimes s} \hat{f} (\bx;\bH) - \D^{\otimes s} f(\bx) \rVert^2\, \diff\bx$, which reads
\begin{align}
\AMISE &\{ \D^{\otimes s} \hat{f} (\cdot; \bH) \} = n^{-1} |\bH|^{-1/2} \tr \{ (\bH^{-1})^{\otimes s} {\bf R} (\D^{\otimes s} K)\} \nonumber\\
&+ \frac{1}{(k!)^2} \tr \big( [ \bI_{d^s} \otimes  \{\bmu_{k}(K)^\top(\bH^{1/2})^{\otimes k}\} ] {\bf R} (\D^{\otimes s+k} f) [\bI_{d^s} \otimes \{(\bH^{1/2})^{\otimes k}  \bmu_{k}(K)\} ]  \big).\label{eq:AMISE}
\end{align}
In \eqref{eq:AMISE}, the first term corresponds to the asymptotic integrated variance (AIV) and the second one to the asymptotic integrated squared bias (AISB).

The roles of the kernel order and the bandwidth matrix are more clearly ascertained from this AMISE form, since  $\AMISE \{ \D^{\otimes s} \hat{f} (\cdot; \bH) \} = O(n^{-1} |\bH|^{-1/2} \lVert \vec \bH^{-1} \rVert^{s} + \lVert \vec \bH \rVert^{k})$.  Suppose that $\bH=\mat Cn^{-\alpha}$ for some positive-definite matrix $\mat C$ and $\alpha>0$. Balancing the asymptotic orders of the AIV and AISB terms in the AMISE, the optimal choice of the bandwidth must satisfy $-1+\alpha (d/2+ s) = -\alpha k$, or $\alpha=2/(d+2s+2k)$. Therefore, with $\bH = \mat Cn^{-2/(d+2s+2k)}$, the resulting minimal AMISE is $\inf_{\bH} \AMISE \{ \D^{\otimes s} \hat{f} (\cdot; \bH) \} = O(n^{-2k/(d+2s+2k)})$. This is the same rate attained in \cite{HP12b} for the estimation of a particular partial derivative,
and can be considerably faster than the $O(n^{-4/(d+2s+4)})$ rate found in \citet[Theorem 3]{CDW11} for a kernel of order $k=2$.

\section{Defying the curse of dimensionality of kernel estimators}\label{sec:curse}

The well-known curse of dimensionality for kernel estimators is illustrated by the previous optimal convergence rate $O(n^{-2k/(d+2s+2k)})$ which slows down as the dimension $d$ increases. The curse is even more severe regarding the derivative order, in the sense that increasing the derivative order by one decreases the performance by as much as increasing the dimensionality by two. Some existing approaches propose
to circumvent this issue by imposing a priori structure on the multivariate density $f$, so that the rate of convergence of the resulting density estimator does not depend on $d$; see, e.g., \cite{NC16}, \cite{LLW23} or \cite{VTA24}, and references therein.

In contrast, we propose an alternative approach based on modifying the kernel to bypass the curse of dimensionality/derivative order.
Observe that the univariate kernel density estimator with a second-order kernel achieves the MISE rate $O(n^{-4/5})$. Our key assertion is that, using a higher-order kernel, it is possible to attain this same rate for any dimension $d$ for an estimator of the $s$th order density derivative. It suffices to choose the kernel order $k$ so that $2k/(d+2s+2k)=4/5$.
That is, by employing a kernel of order $k=2(d+2s)$ we achieve a MISE rate $O(n^{-4/5})$ for the estimation of the $s$th density derivative in any dimension $d$.

\subsection{Analytical finite-sample gains for density estimation}
Since estimating the $s$th derivative of a $d$-dimensional density shares the same degree of difficulty, in terms of convergence rates, as estimating a $(d+2s)$-dimensional density, in this section we focus on $s=0$ without loss of generality.

The preceding argument for selecting the kernel order raises two potential issues. First, the bias reduction provided by a higher-order kernel requires the unknown density to possess correspondingly higher-order derivatives. This smoothness condition is essential for the validity of the bias expansion and becomes stronger as the selected kernel order increases with the dimension. The resulting dimension-independent convergence rate exponent should therefore be viewed as applying to progressively smoother classes of densities. Smoothness conditions are common in kernel smoothing, and are distinct from the structural assumptions discussed above, since they constrain the local regularity of $f$ without imposing sparsity, independence, or an underlying lower-dimensional representation.

The second question is that, while the use of a higher-order kernel helps to keep the asymptotic error at the same rate as in the univariate case, it may be uncertain whether this asymptotic improvement also translates into finite-sample gains. To explore this issue, \citet[Section~4.5.2]{S86} investigates the sample sizes required to achieve a certain accuracy when estimating the $d$-variate standard normal density at the origin, as $d$ grows. \cite{SW91} elaborate on this investigation and examine several measures of accuracy, ultimately concluding that they all produce comparable outcomes. So here we focus on the relative root mean squared error $${\rm RRMSE}_n(d)={\rm MSE}_{\bf 0}(\bH_{\bf 0})^{1/2}/f({\bf 0}),$$ where $\bH_{\bf 0}$ is the bandwidth matrix that minimizes the mean squared error ${\rm MSE}_{\bf 0}(\bH)=\mathbb E[\{\hat f({\bf 0};\bH)-f({\bf 0})\}^2]$ for a sample of size $n$.

To investigate the finite-sample gains from higher-order kernels we examine the case when $f=\phi$ and the kernel is given by
\begin{align*}
G_{k}(\bx)
&= \sum_{j=0}^{r-1}\frac{(-1)^j}{j!2^j}(\vec^\top\bI_d)^{\otimes j}\D^{\otimes 2j}\phi(\bx),
\end{align*}
where $\phi(\bx)=(2\pi)^{-d/2}\exp(-\frac12\bx^\top\bx)$ is the density of the $d$-variate standard Gaussian distribution. It will be shown in Section~\ref{sec:gaussian} that $G_k$ is a kernel of order $k=2r$, and an explicit exact expression for ${\rm MSE}_{\bf 0}(\bH)$ is derived in Theorem \ref{thm:MSE0} in the Supplementary Material. Such an expression can then be numerically minimized to obtain $\bH_{\bf0}$ and the corresponding value of ${\rm RRMSE}_n(d)$. Next, we compute the equivalent sample size $n_0(d)$ required to achieve the same RRMSE in the $d$-dimensional case as in the univariate case. Following \cite{SW91}, we start with $d=1$ and a sample size $n=50$, which yields ${\rm RRMSE}_{50}(1)=0.145$, and then for $d>1$ we find
$$n_0(d) = \min \{ n\in\mathbb N\colon {\rm RRMSE}_n(d) \leq {\rm RRMSE}_{50}(1) \}.$$

We compare the usual density estimator that employs the same second-order kernel $G_2=\phi$ along all the dimensions $d=1,2,\ldots,8$, with the proposed strategy of employing the higher-order kernel $G_k$ with $k=2d$.
The equivalent sample sizes $n_0(d)$ for $K=G_2$ and $K=G_{2d}$ are shown in Table \ref{tab:rrmse}. Its first row, which corresponds to $K=G_2$, reproduces the equivalent sample sizes (with some minor numerical differences) in Table 3 of \citet{SW91}. The sample sizes required to achieve the same ${\rm RRMSE}_{50}(1)$ using a second-order kernel estimator increase rapidly with the dimension, requiring $n_0(8)\approx 7.9$ million data points in dimension $d=8$ to maintain the same accuracy level as the univariate estimator with $n=50$ data points. In stark contrast, the second row in Table~\ref{tab:rrmse} shows that a kernel of order $k=2d$ requires a feasible number of $n_0(8)=6\,956$ data points, which is about $1\,100$ times fewer than with a second-order kernel, to maintain the same accuracy level.

\begin{table}[!ht]
    \centering
\begin{tabular*}{\textwidth}{@{\extracolsep{\fill}}crrrrrrrr@{}}
  \toprule
  & \multicolumn{8}{c}{Dimension ($d$)} \\
  \cmidrule(lr){2-9}
  Kernel & \multicolumn{1}{c}{1} & \multicolumn{1}{c}{2} & \multicolumn{1}{c}{3}
         & \multicolumn{1}{c}{4} & \multicolumn{1}{c}{5} & \multicolumn{1}{c}{6}
         & \multicolumn{1}{c}{7} & \multicolumn{1}{c}{8} \\
  \midrule
  $G_2$    & 50 & 308 & 1\,469 & 7\,150 & 37\,243 & 208\,441 & 1\,245\,809 & 7\,894\,498 \\
  $G_{2d}$ & 50 & 135 &    295 &    589 &     1\,124 &      2\,093 &         3\,835 &      6\,956 \\
  \bottomrule
\end{tabular*}
    \caption{Equivalent RRMSE sample sizes $n_0(d)$ as a function of dimension $d$ for kernel estimators of the standard Gaussian density at the origin. The first row corresponds to a kernel estimator of order $k=2$, and the second row corresponds to a higher-order kernel estimator of order $k=2d$.}
    \label{tab:rrmse}
\end{table}

Based on the results for the second-order kernel, \citeauthor{SW91} affirmed in their discussion that `reasonably accurate estimates of the entire density surface are feasible for at least 5--6 dimensions'.
In view of Table \ref{tab:rrmse} we can safely assert that the proposed strategy with higher-order kernels dramatically widens the applicability of kernel density estimators for higher-dimensional data.

\subsection{Empirical finite-sample gains for density estimation}

The previous results are analytical, in the sense that they are based on exact expressions of the mean squared error to estimate the density at a fixed point. To verify whether the gains of higher-order kernels persist when the whole density is estimated in an empirical scenario, we investigate the class of normal mixture densities $f(\bx)=\sum_{\ell=1}^Lw_\ell\phi_{\bSigma_\ell}(\bx-\bmu_\ell)$, where the weights $w_\ell$ are positive and sum to one. We detail here the simplest member of the class, the standard normal density, and defer the study of two normal mixtures, which leads to the same conclusions, to the Supplementary Material.

Given a random sample $\bX_1,\dots,\bX_n$ from $f$, to evaluate the performance of the kernel density estimator $\hat f(\cdot;\bH)$ we use the relative $L_2$ error $[{\rm ISE}\{\hat f(\cdot;\bH)\}/R(f)]^{1/2}$, where the integrated squared error is defined as ${\rm ISE}(\bH)=\int_{\mathbb R^d}\{\hat f(\bx;\bH)-f(\bx)\}^2\,\diff\bx$; dividing by $R(f)=\int_{\mathbb R^d} f(\bx)^2\,\diff\bx$ makes the errors comparable across dimensions. This is a random quantity; it measures the global error of the kernel density estimator for the sample at hand, instead of assuming a prototype, average sample. Theorem~\ref{thm:ise} in the Supplementary Material provides an exact expression of ${\rm ISE}(\bH)$ without any numerical integration.

\begin{figure}[!ht]
    \centering
    \includegraphics[width=\linewidth]{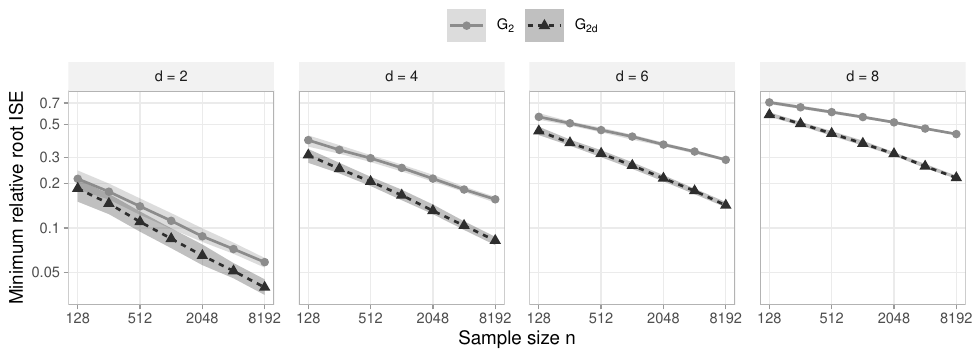}
    \caption{Minimum relative root ISE for the standard $d$-variate normal target density, as a function of the sample size ($n$) for each dimension ($d$), using the second-order kernel $G_2$ (light gray, circles, solid line) and the higher-order kernel $G_{k}$ of order $k=2d$ (dark gray, triangles, dashed line). Lines join the medians over $B=100$ samples and bands span the interquartile range. Both axes are log-scaled.}
    \label{fig:isenorm}
\end{figure}

To explore the empirical consequences of the higher-order kernel strategy for $d=2,4,6,8$,
we draw $B=100$ samples from a standard $d$-variate Gaussian density of sizes $n=128,256,\dots,8192$, and compute the minimum relative root ISE using the exact formula in Theorem~\ref{thm:ise}. Figure \ref{fig:isenorm} shows the median and the quartiles of the minimum relative root ISE as a function of $n$ (on a log-log scale).

The log-log scale allows us to identify the line slopes as the convergence rates. The lines for $k=2$ visibly flatten as $d$ grows, while those corresponding to $k = 2d$ remain steeper, and maintain a similar slope across all the dimensions. For $d=2$ the advantage of using a kernel of order $k=2d$ is not substantial, but the differences between the two kernel strategies become more and more considerable as the dimension increases, and for $d=8$ there is a clear advantage for the higher-order kernel estimator for all sample sizes considered.

\subsection{Advantages of higher-order kernels for experimental data analysis}

To investigate the gains of higher-order kernels within an experimental data scenario we consider a clustering task. The nonparametric mean shift algorithm introduced by \cite{FH75} is a variant of the gradient ascent method that can be employed as a clustering tool. Every data point is iteratively shifted along the ascent path of the estimated density gradient until it eventually reaches a density mode, and then clusters are formed by grouping together all the data points attracted by the same density mode. The ultimate goal at the population level is the partition of the space into the domains of attraction of the density modes, as described in \citet{Ch15}.

For a generic initial point $\by=\by_0$ the standard update of the iterative algorithm is
\begin{equation}\label{eq:ms}
\by_{j+1}=\by_j+\bH\,\D\hat f(\by_j;\bH)\big/\hat f(\by_j;\bH),\quad j=0,1,2,\ldots,
\end{equation}
using a second-order kernel both for the gradient and the density estimate. Thus, it uses the common bandwidth $\bH$ as the step matrix, normalized by the estimated density to take larger steps in low-density zones. We suggest enhancing the mean shift algorithm by using higher-order kernels. Since its accuracy is mainly driven by the gradient estimate \citep{CGW16}, our proposal is to modify \eqref{eq:ms} as
\begin{equation}\label{eq:ms2}
\by_{j+1}=\by_j+\bH_2\,\D\hat f_k(\by_j;\bH_k)\big/\hat f(\by_j;\bH_2),\quad j=0,1,2,\ldots,
\end{equation}
where the bandwidth $\bH_2$ acts both as the step matrix and as the bandwidth of the second-order kernel density estimate $\hat f$, and the estimator $\D \hat f_k$ is based on a kernel of order $k$, with its own bandwidth $\bH_k$.

Here we consider the flow cytometry data from the Human ImmunoPhenotyping Consortium \citep{Fi16} included in the \textsf{R} package \texttt{cytometree} \citep{CAGHT18}. They consist of six markers measured on $n=33\,992$ cells, manually classified into ten populations with sizes ranging from 79 to 11\,267 cells. The goal is to discover these populations from the markers alone, and then to employ the true labels to assess the quality of the data partition thus obtained. The clustering algorithms were applied to the first $d$ principal components of the standardized markers, for $d=2,\dots,6$.

We compare the usual mean shift algorithm \eqref{eq:ms} with its higher-order version \eqref{eq:ms2}. In the absence of sophisticated bandwidth selection methods for higher-order kernel smoothing, we use normal-mixture reference selectors for $\bH_2$ and $\bH_k$ (see Section \ref{sec:nm_bandwidths} below), with the reference mixture fitted by the \textsf{R} package \texttt{mclust} \citep{SFMR16}. As a benchmark, we include the modal clustering of the fitted mixture itself, whose clusters are the domains of attraction of the mixture modes \citep{Ch19}. The more common approach of identifying clusters with mixture components is not competitive here, since the BIC selected between 11 and 34 components, leading to misclassification rates (MR) between 0.43 and 0.74.

\begin{figure}[!ht]
    \centering
    \includegraphics[width=0.6\linewidth]{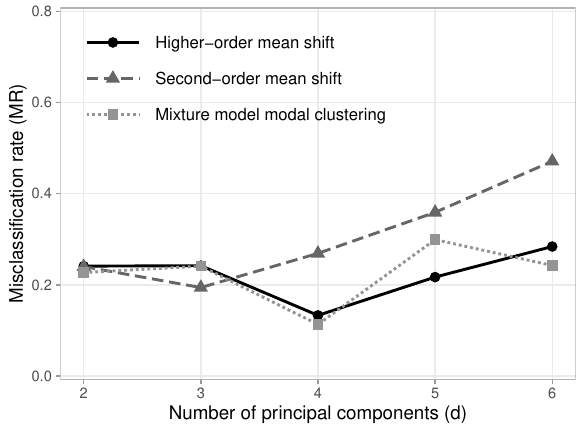}
    \caption{Misclassification rate (MR) of the clusterings of the flow cytometry data, as a function of the number $d$ of principal components: higher-order mean shift, $k=2d+4$ (black circles and solid line), second-order mean shift (mid gray triangles and dashed line), and modal clustering of the normal mixture fit (light gray squares and dotted line).}
    \label{fig:kms}
\end{figure}

Figure~\ref{fig:kms} shows the MR of the three methods as $d$ increases. The two mean shift variants perform similarly for $d=2$, and the second-order one is more accurate for $d=3$. From then on, however, its MR increases steadily, up to $0.47$ for $d=6$, as it splits the data into more and more clusters, from 6 clusters for $d=2$ to 21 clusters for $d=6$. The higher-order mean shift is less affected by the dimension: it finds between 5 and 12 clusters, and its MR is about $40$--$50\%$ lower for $d=4,5,6$. Compared to the modal clustering of the mixture fit, it performs similarly for $d\leq 4$, better for $d=5$ and worse for $d=6$. These results suggest that the gains of higher-order kernels also carry over to mean shift clustering as the dimension increases.

\section{Multivariate kernels of arbitrary order} \label{sec:jack}

The results in the previous section establish that higher-order kernels constitute an effective tool in defying the curse of dimensionality for kernel estimation. In this section we present the more technical developments to generate higher-order kernels given an arbitrary spherically symmetric second-order base kernel $K_2$.

In the univariate context, \citet{JF93} show in their seminal paper that many fourth-order kernels $K_4$ are special cases of a generalized jackknifing formulation. This consists of taking a linear combination $K_4(x)=\alpha K_2(x)+\beta L(x)$ of a second-order kernel $K_2$ and an arbitrary symmetric function $L$. If we denote by $m_j(g)=\int_{\mathbb R}x^j g(x)\,\diff x$ the scalar $j$th moment of an arbitrary univariate function $g$, then, imposing the conditions that $K_4$ must integrate to one and have null second-order moment, it immediately follows that the coefficients $\alpha$, $\beta$ must be
\begin{equation}\label{eq:gj}
	\alpha=\frac{m_2(L)}{m_2(L)-m_2(K_2)m_0(L)},\quad \beta=-\frac{m_2(K_2)}{m_2(L)-m_2(K_2)m_0(L)},
\end{equation}
assuming $m_2(L)\neq m_2(K_2)m_0(L)$.

The function $L$ can be in general independent of $K_2$, though the most promising cases arise when $L$ is related to the base kernel $K_2$.
Among many possibilities, \citet{JF93} and \citet{F95} highlight the choices of  $L(x)=x^2K_2(x)$ (polynomial multiple of $K_2$), $L=K_2''$ (second derivative of $K_2$), $L(x)= x K_2' (x)$ (polynomial multiple of the derivative of $K_2$) and $L=K_2*K_2$ (self-convolution of $K_2$). The formulas for the corresponding coefficients for these choices are summarized in Table \ref{tab:order4}. Note that the constructions based on the polynomial multiple of the derivative and convolution are quite simple, since their coefficients do not depend on the base kernel $K_2$, while those based on a polynomial multiple or the second derivative have one or both of the coefficients depending on $K_2$. On the other hand, though, using a polynomial multiple means that no further functional calculations are needed, while the others involve computing derivatives or convolutions.

\begin{table}[t]
	\centering
	\begin{tabular}{lcc}
		\toprule
		$L(x)$ & $\alpha$ & $\beta$ \\ \midrule
		$x^2K_2(x)$ & $\frac{m_4(K_2)}{m_4(K_2)-m_2(K_2)^2}$ & $\frac{-m_2(K_2)}{m_4(K_2)-m_2(K_2)^2}$ \\
		$K_2''(x)$ & $1$ & $-\frac12m_2(K_2)$ \\
		$xK_2'(x)$ & $\frac32$ & $\frac12$ \\
        $K_2*K_2(x)$	& $2$ & $-1$ \\ \bottomrule
	\end{tabular}
	\caption{Coefficients for the generalized jackknifing construction of the fourth-order kernel $K_4(x) = \alpha K_2 (x) + \beta L(x)$.}
	\label{tab:order4}
\end{table}

In the multivariate setting we define a type of scalar moment by writing $m_j(K)=\int_{\mathbb R^d}\|\bz\|^{j}K(\bz) \,\diff\bz$. Notice that these scalar moments $m_j(K)$ and the previously defined vector moments $\bmu_j(K)$ generalize, in different directions, the usual notion of a univariate moment. The multivariate scalar moments are unequivocally determined by the vector moments for even $j$, since $m_j(K)=(\vec^\top\bI_d)^{\otimes j/2}\bmu_j(K)$. We show below that the converse is also true for spherically symmetric kernels $K$; i.e., the vector $\bmu_j(K)$ can be fully recovered from the scalar $m_j(K)$.

A kernel $K$ is spherically symmetric if there exists a profile $\kappa\colon[0,\infty)\to\mathbb R$ such that $K(\bx)=\kappa(\|\bx\|)$.
Denote by $\mathbb S^{d-1}=\{\bx\in\mathbb R^d\colon\|\bx\|=1\}$ the $(d-1)$-dimensional unit sphere in $\mathbb R^d$, and by $\sigma_{d-1}$ the usual surface area measure on $\mathbb S^{d-1}$, so that $\omega_{d-1}=\sigma_{d-1}(\mathbb S^{d-1})=2\pi^{d/2}/\Gamma(d/2)$. Let $\bmoment_{d,j}=\bmu_{j}(u_{d-1})\in\mathbb R^{d^j}$ be the $j$th vector moment of the uniform density $u_{d-1}$ on $\mathbb S^{d-1}$ with respect to $\sigma_{d-1}$. It is shown in \citet[][]{CGM26} that $\bmoment_{d,j}={\mathbf 0}$ if $j$ is odd and $\bmoment_{d,2s}=\vartheta_{d,2s}\,\S_{d,2s}(\vec\bI_d)^{\otimes s}$ with $\vartheta_{d,2s}=\prod_{\ell=0}^{s-1}(2s-2\ell-1)/(d+2\ell)$. Here,  $\S_{d,k}\in\mathcal M_{d^k\times d^k}$ is the symmetrizer matrix, introduced in \cite{Hol85}, which is implicitly defined by the property that, for any choice of $k$ vectors $\bv_1,\dots,\bv_k\in\mathbb R^d$, it holds that $k!\,\S_{d,k}(\bv_1\otimes\cdots\otimes\bv_k)=\sum_{\sigma\in\mathcal P_k}(\bv_{\sigma(1)}\otimes\cdots\otimes\bv_{\sigma(k)}),$ where $\mathcal P_k$ stands for the set of all permutations of $\{1,\dots,k\}$. See also \cite{CD15} for the practical computation and further uses of the symmetrizer matrix in Statistics.

Theorem~\ref{thm:scalar} gives expressions for the vector moments of any spherically symmetric $K$ in terms of the simpler vector moments of a uniform density on a unit sphere. These serve to express succinctly the moments of higher-order kernels.

\begin{theorem}\label{thm:scalar}
	Let $K(\bx)=\kappa(\|\bx\|)$ be a spherically symmetric kernel.
	\begin{enumerate}[label=(\roman*)]
		\item If $\int_{\mathbb R^d}\|\bx\|^j|K(\bx)|\,\diff\bx<\infty$, then
		$\bmu_j(K)=\bmoment_{d,j}\,\omega_{d-1}\int_0^{\infty}r^{j+d-1}\kappa(r)\,\diff r$ is the $j$th vector moment of $K$.
		As a consequence, $\bmu_j(K)={\mathbf 0}$ for all odd $j$, and hence the order of a spherically symmetric kernel must be even.
		\item If $\int_{\mathbb R^d}\|\bx\|^{2s}|K(\bx)|\,\diff\bx<\infty$, then
			$\bmu_{2s}(K)=m_{2s}(K)\,\bmoment_{d,2s}$ is the $(2s)$th vector moment of $K$,
        where $\bmoment_{d,2s}=\vartheta_{d,2s}\,\S_{d,2s}(\vec\bI_d)^{\otimes s}$ and $\vartheta_{d,2s}=\prod_{\ell=0}^{s-1}(2s-2\ell-1)\big/(d+2\ell)$.
	\end{enumerate}
\end{theorem}

As a consequence of Theorem \ref{thm:scalar}, since $\bmoment_{d,2s}\neq{\mathbf 0}$, it follows that $\bmu_{2s}(K)={\mathbf 0}$ if and only if $m_{2s}(K)=0$, so the order of $K$ can be determined by inspecting the scalar moments $m_{j}(K)$.
We also obtain that the second-order moment of a spherically symmetric kernel $K_2$ can be written as $\bmu_2(K_2)=d^{-1}m_2(K_2)\vec\bI_d$. So if $L$ is an arbitrary spherically symmetric function then, as in the univariate case, a linear combination $K_4(\bx)=\alpha K_2(\bx)+\beta L(\bx)$ with the same coefficients as in (\ref{eq:gj}) also defines a fourth-order kernel. 

However, the higher-order strategy in Section \ref{sec:curse} to attenuate the curse of dimensionality requires kernels of order greater than four. So we aim for maximal generality by deriving multivariate kernels of arbitrary higher order from a second-order base kernel. Explicit formulas for kernels of orders 4 and 6 are given in Section \ref{sec:K4K6} of the Supplementary Material.

\subsection{Polynomial multiple of the base kernel}\label{sec:poly-mult}

In the univariate case, using a polynomial multiple of a kernel stands out as a common way to construct higher-order kernels. This procedure can be cast in the framework of generalized jackknifing, and it is also at the root of building families of higher-order kernels from a base kernel of order $2$ which satisfy certain optimality properties \citep{Be93}. Multivariate polynomial multiples of a kernel were also considered in \citet{AB00}.

Following this approach, a multivariate fourth-order kernel can be obtained by taking $L(\bx)=(\bx^\top\bx)K_2(\bx)$ in the generalized jackknifing scheme. This function $L$ is  spherically symmetric with $ \bmu_j(L)=\{\bI_{d^j}\otimes(\vec^\top\bI_d)\} \bmu_{j+2}(K_2)$ for all $j$. Hence it follows that $m_j(L)=m_{j+2}(K_2)$, which leads to the fourth-order kernel $K_4(\bx)=\{m_4(K_2)-m_2(K_2)\bx^\top\bx\}K_2(\bx)/\{m_4(K_2)-m_2(K_2)^2\}$, similarly to the univariate case.

Theorem \ref{thm:poly-mult} asserts a construction for a kernel of arbitrary even order $k$ as a polynomial multiple of a base kernel of order $2$.

\begin{theorem}\label{thm:poly-mult}
	Let $K_2$ be a spherically symmetric kernel of order 2 with $m_4(K_2)\neq m_2(K_2)^2$. Take $K_4(\bx)=\{m_4(K_2)-m_2(K_2)\bx^\top\bx\}K_2(\bx)/\{m_4(K_2)-m_2(K_2)^2\}$ as the corresponding polynomial multiple kernel of order 4. Then a polynomial multiple kernel of order $k=2r\geq 6$ based on $K_2$ is obtained by the recurrence relation
	\begin{equation}\label{eq:rec-poly-mult}
		K_k(\bx)=(\alpha_r+\beta_r)^{-1}\{(\alpha_r-\bx^\top\bx)K_{k-2}(\bx)+\beta_rK_{k-4}(\bx)\},
	\end{equation}
	where the coefficients are $\alpha_r=m_{k}(K_{k-2})/m_{k-2}(K_{k-2})-m_{k-2}(K_{k-4})/m_{k-4}(K_{k-4})$ and $\beta_r=m_{k-2}(K_{k-2})/m_{k-4}(K_{k-4})$, assuming that $\alpha_r+\beta_r\neq0.$

	Given a spherically symmetric kernel $K_2$ of order $2$, if this recurrence is repeatedly iterated, the polynomial multiple kernel of order $k=2r$ is $$K_k(\bx)=K_2(\bx)\sum_{j=0}^{r-1}c_j(\bx^\top\bx)^j,$$
    where $\bm c=(c_0,c_1,\dots,c_{r-1})$ is the first column of ${\mathbf M}_r^{-1}$, assuming that the matrix ${\mathbf M}_r=\big(m_{2i+2j}(K_2)\big){}_{i,j=0}^{r-1} \in \mathcal M_{r\times r}$ is invertible. The $k$th moment of $K_k$ is $\bmu_k(K_k)=m_k(K_k)\bmoment_{d,k}$, with scalar moment $m_k(K_k)=\big(m_{k}(K_2),\dots,m_{2k-2}(K_2)\big)^\top\bm c$.
\end{theorem}

The proof of Theorem~\ref{thm:poly-mult} establishes that the vector of coefficients ${\bm c}$ is the unique solution to a system of linear equations whenever ${\mathbf M}_r$ is invertible, so that $K_k$ is uniquely determined. The matrix ${\mathbf M}_r$ is a Hankel matrix; even though its inverse cannot be written explicitly, there exist specialized algorithms to compute it efficiently \citep[see][]{T65}.

A disadvantage of the recursive form in this case is that the coefficients $\alpha_r, \beta_r$ rely on the knowledge of the moments $m_{2s}(K_{2s})$ and $m_{2s+2}(K_{2s})$ for $s=r-1,r-2$. However, these can also be obtained recursively.
Using \eqref{eq:rec-poly-mult} we find that
$    m_{2j}(K_{2r})=(\alpha_r+\beta_r)^{-1}\{\alpha_r m_{2j}(K_{2r-2})- m_{2j+2}(K_{2r-2})+\beta_r m_{2j}(K_{2r-4})\}$.
The right-hand side involves $m_{2j+2}(K_{2r-2})$,
a higher-order moment of a lower-order kernel, which implies that eventually it is necessary to know all the sufficiently high-order moments of $K_2$. It can be verified that it suffices to know all the moments up to $m_{2k-4}(K_2)$ to compute $K_{k}$ recursively. Note that this requirement is the same for the non-recursive form, since the matrix  ${\mathbf M}_r$ involves all the scalar moments of $K_2$ up to $m_{4r-4}(K_2)$.

\subsection{Derivative of the base kernel}

In the univariate case another possibility is to employ $L(x)=K_2''(x)$. This is particularly appealing since the resulting fourth-order kernel $K_4(x)=K_2(x)-\frac12m_2(K_2)K_2''(x)$ can be seen as the result of subtracting an asymptotic bias estimate from the original second-order kernel estimator \cite[Example 2.3]{JF93}.

In the multivariate case, $K_2$ and $\D^{\otimes 2}K_2$ cannot be directly combined, since the latter is not a scalar, but a vector. However, when the bandwidth matrix is a scalar multiple of the identity, the bias-correction idea can be used to motivate the choice $L(\bx)=(\vec\bI_d)^\top\D^{\otimes 2}K_2(\bx)$. It can be verified that this $L$ is spherically symmetric whenever $K_2$ is,
and that $m_0(L)=0$ and $m_2(L)=2d$, so that the generalized jackknifing scheme leads to the fourth-order kernel $K_4(\bx)=K_2(\bx)-\frac12d^{-1}m_2(K_2)(\vec\bI_d)^\top\D^{\otimes 2}K_2(\bx)=K_2(\bx)-\frac12\bmu_2(K_2)^\top\D^{\otimes 2}K_2(\bx)$.

While the generalization to higher-order kernels no longer admits a motivation in terms of higher-order bias correction, Theorem~\ref{thm:deriv} presents a general procedure for obtaining a kernel of arbitrary even order as a linear combination of the even derivatives of a second-order base kernel.

\begin{theorem}
	\label{thm:deriv}
	A kernel of order $k=2r\geq4$ can be constructed as a combination of even derivatives by the recurrence relation
	$$K_{k} (\bx) = K_{k-2}(\bx)-\frac{1}{(k-2)!}\bmu_{k-2}(K_{k-2})^\top\D^{\otimes k-2}K_{2}(\bx)$$  where $K_2,K_{k-2}$ are spherically symmetric kernels of order $2$ and $k-2$ respectively.

    Given a spherically symmetric second-order kernel $K_2$, if this recurrence is repeatedly iterated, the resulting kernel of order $k=2r$ is
    \begin{align*}
    K_k(\bx) &= K_2(\bx)-\sum_{j=1}^{r-1}\frac{1}{(2j)!}\bmu_{2j}(K_{2j})^\top\D^{\otimes 2j}K_2(\bx)
    =\sum_{j=0}^{r-1}\bm c_j^\top\D^{\otimes 2j}K_2(\bx)
    \end{align*}
    where the vectors $\bm c_j\in\mathbb R^{d^{2j}}$ are recursively computed as
    \begin{equation}\label{eq:deriv-coef}
	c_0=1,\qquad \bm c_j=-\sum_{\ell=0}^{j-1}\frac{1}{(2j-2\ell)!}\bm c_\ell\otimes\bmu_{2j-2\ell}(K_2)\quad\text{for }j=1,2,\dots,r-1.
    \end{equation}
    The $k$th order moment of $K_k$ is $\bmu_{k} (K_{k}) = m_k(K_k)\bmoment_{d,k}$, with scalar moment $m_k(K_k)=(-1)^{r+1}(2r)!|\mat \Upsilon_r| \vartheta_{d,2r}^{-1}$, where
	$$\mat \Upsilon_r=\begin{bmatrix}
		\upsilon_1 & 1 & 0 & \cdots & 0 \\
		\upsilon_2 & \upsilon_1 & 1 & \cdots & 0 \\
        \upsilon_3 & \upsilon_2 &\upsilon_1 &\cdots&0\\
		\vdots & \vdots & \vdots & \ddots & \vdots \\
		\upsilon_r & \upsilon_{r-1} & \upsilon_{r-2} & \cdots & \upsilon_1
	\end{bmatrix}\in\mathcal M_{r\times r},\text{ with }\upsilon_j=\vartheta_{d,2j}m_{2j}(K_2)/(2j)!.
	$$
\end{theorem}

Note that the first non-recursive form depends on the moments of lower-order kernels. These can be explicitly computed in terms of higher-order moments of $K_2$ using the determinant formula given in Theorem~\ref{thm:deriv}. In any case, to obtain the $k$th order kernel $K_k$ it is necessary to know all the moments of $K_2$ up to $\bmu_{k-2}(K_2)$.

\subsection{Polynomial multiple of derivatives of the base kernel}

The class of multivariate higher-order kernels based on polynomial multiples of the kernel derivatives encounters substantial technical difficulties compared to the univariate case. As in the previous section, it is necessary to consider vectorized kernel derivatives, and Kronecker powers of a vector variable involved in the corresponding vector polynomial multiples. We rely on recent advances in the differentiation of functions of a vector variable to obtain a precise formulation \citep{CD21}.

Theorem~\ref{thm:iter-deriv} presents the recurrence relation for the construction of a kernel of order $k$ from a kernel of order $k-2$ and its gradient, as well as a general procedure for obtaining a kernel of arbitrary even order $k\geq 4$ from a second-order base kernel. We require the double factorial notation: $n!!=\prod_{\ell=0}^{\lceil n/2\rceil-1}(n-2\ell)$, i.e., $n!!=n(n-2)(n-4)\cdots4\cdot 2$ for even $n$, and $n!!=n(n-2)(n-4)\cdots 3\cdot 1$ for odd $n$. The latter is also known as the odd factorial, and the notation ${\rm OF}(2m)=(2m-1)!!=(2m)!/(m!2^m)$ is also commonly employed.
\begin{theorem}
	\label{thm:iter-deriv}
	For $k \geq4$, the kernel of order $k=2r$ based on a polynomial multiple of the derivative is obtained by the recurrence relation
	$${K_{k} (\bx) = \frac{1}{k-2} \{(k+d-2) K_{k-2}(\bx) + \bx^\top \D K_{k-2}(\bx)\}}$$  where $K_{k-2}$ is a spherically symmetric kernel of order $k-2$.

    Given a spherically symmetric second-order kernel $K_2$, if this recurrence is repeatedly iterated, the resulting kernel of order $k=2r$ is
	\begin{equation}
		K_k(\bx)=\sum_{j=0}^{r-1}c_{r,j}(\bx^{\otimes j})^\top\D^{\otimes j}K_2(\bx),\label{eq:pmd_kernel}
	\end{equation}
	where, for $j=0,1,\dots,r-1$,
	\begin{align*}
	    c_{r,j} &= \frac{1}{(r-1)!2^{r-1}}\sum_{\ell=0}^j(-1)^{j-\ell}\frac{(d+\ell+2r-2)!!}{\ell!(j-\ell)!(d+\ell)!!}.
	\end{align*}
    The $k$th order moment of $K_k$ is $\bmu_{k} (K_{k}) = (-1)^{r+1} \bmu_k(K_2) = m_k(K_k)\bmoment_{d,k}$ with scalar moment $m_k(K_k) = (-1)^{r+1} m_k(K_2)$.
\end{theorem}

Theorem~\ref{thm:iter-deriv} includes the coefficient $k+d-2$ for $K_{k-2}$, which is not obvious to guess from the established univariate formula $K_{k} (x) = \frac{1}{k-2} \{(k-1) K_{k-2}(x) + x K_{k-2}'(x)\}$ \citep{JF93}.
To our knowledge, the explicit form for the general coefficients in (\ref{eq:pmd_kernel}) had not previously been identified, even in the univariate case. Note that, for this construction, the coefficients do not depend on the base kernel $K_2$.

\subsection{Twicing kernel}

The twicing kernel has the notable property that it not only reduces the pointwise bias $K_\bH*f(\bx)-f(\bx)$ asymptotically, it also yields a reduction of the exact, non-asymptotic $L_2$ bias for every $\bH$. That is, if $K_4$ is the twicing fourth-order kernel based on $K_2$, then $\int_{\mathbb R^d}\{K_{4,\bH}*f(\bx)-f(\bx)\}^2 \,\diff\bx\leq\int_{\mathbb R^d}\{K_{2,\bH}*f(\bx)-f(\bx)\}^2 \,\diff\bx$ for all $\bH$, provided that the Fourier transform of $K_2$ belongs to $[0,1]$.

Theorem~\ref{thm:twicing} shows the recurrence relation to obtain a twicing kernel of even order $k\geq 4$, given kernels of orders $2$ and $k-2$, respectively, as well as a closed form expression for a twicing kernel of an arbitrary even order $k$ from a second-order kernel. Its statement is heavily inspired by \cite{Ab95}, but the proof given here is substantially different.

\begin{theorem}
	\label{thm:twicing}
	For $k\geq4$, the twicing kernel of order $k=2r$ is obtained by the recurrence relation
	$$K_{k} (\bx) = (K_2 + K_{k-2} - K_2*K_{k-2})(\bx)$$
	where $K_2, K_{k-2}$ are spherically symmetric kernels of order $2$ and $k-2$ respectively.

    Given a spherically symmetric second-order kernel $K_2$, if the twicing recurrence is repeatedly iterated, the resulting kernel of order $k=2r$ is
	$$
	K_{k} (\bx) = \sum_{j=1}^{r} (-1)^{j+1} \binom{r}{j} K_2^{*j} (\bx)
	$$
	where $K_2^{*j}$ is the $j$-fold self-convolution of $K_2$, i.e. $K_2^{*1} = K_2$, $K_2^{*2} = K_2*K_2$ etc.
	The $k$th moment of $K_k$ is $\bmu_{k} (K_{k}) = (-1)^{r+1} (2r)!2^{-r}\S_{d,2r} \bmu_2(K_2)^{\otimes r} = m_k(K_k) \bmoment_{d,2r}$ with scalar moment $m_k(K_k) = (-1)^{r+1} (2r)!(2d)^{-r} m_2(K_2)^r\vartheta_{d,2r}^{-1}$.
\end{theorem}

\section{Beta- and Gaussian-based kernels} \label{sec:gaussian}

So far, we have considered generating higher-order kernels for an arbitrary second-order kernel $K_2$ in Theorems~\ref{thm:poly-mult}--\ref{thm:twicing}. In this section, we consider the special cases for beta- and Gaussian-based kernels, which are the most widely used kernel families in kernel estimation for data analysis.

\subsection{Beta-based higher-order kernels}
Given a nonnegative integer $p$, the univariate second-order $p$th beta kernel is $K_2(x;p) = c_p (1-x^2)^p \indi{|x| \leq 1}$. Notice that $K_2(x;p)$ is a polynomial of degree $2p$ on $[-1,1]$.
The normalizing constant is $c_p = (2p+1)!/\{2^{2p+1} (p!)^2\}= 1/ B(p+1, 1/2)$
where $B(a,b) = \Gamma(a)\Gamma(b)/\Gamma(a+b)$ is the beta function \citep{MN88}.
For $p=0,1,2,3$, the resulting kernels are known as the uniform, Epanechnikov,
biweight and triweight kernels respectively.
The popularity of this family stems from its desirable mathematical
properties. The uniform kernel can be considered the simplest kernel, and it is asymptotically optimal for kernel distribution function estimation \citep{J90}; the Epanechnikov
kernel has a similar property with respect to the target density $f$ \citep{Ep69}, and the biweight and triweight kernels possess a minimal
MISE with respect to the gradient and curvature of $f$ \citep{Mu84}. The Gaussian kernel $\phi$ is not a member of the beta family, but is the limiting case as $p \rightarrow\infty$ \citep{MN88}.

The spherically symmetric multivariate second-order $p$th beta kernel is obtained
by substituting $x^2 = \bx^\top \bx$ into the univariate kernel:
\begin{align*}
K_2(\bx;p) &= c_p (1-\bx^\top \bx)^p \, \indi{\bx^\top \bx \leq 1}
\end{align*}
where $c_p = \{\prod_{i=1}^p (d+2i) \}  / (p! 2^pv_d ) = 2/\{d v_d B(p+1, d/2)\}$ and $v_d = \pi^{d/2}/\Gamma(d/2+1)$ is the hyper-volume of the unit ball $\mathbb{B}_d=\{\bx\colon \bx^\top \bx \leq 1\}$ \citep{Du15}.
Beta kernels are compactly supported on the unit ball, which can be more suitable for bounded data than the infinitely supported Gaussian kernels.

A concise closed form for the $k$th order beta-based kernel is given in the following theorem.

\begin{theorem}
\label{thm:beta}
For $p\geq r\geq 1$, the $p$th beta-based kernel of order $k=2r$ is
\begin{align*}
K_{k}(\bx;p)
&= \frac{c_p}{(r-1)!} \sum_{j=0}^p (-1)^j \binom{p}{j}  \frac{\Gamma(d/2+j+r)}{\Gamma(d/2+j+1)}(\bx^\top\bx)^j\indi{\bx^\top \bx \leq 1}.
\end{align*}
The $k$th moment of $K_k(\cdot;p)$ is $$ \bmu_{k} \{K_{k}(\cdot;p)\} = (-1)^{r+1}c_p \sum_{j=0}^p (-1)^{j} \binom{p}{j} \gamma_{d,2r+2j}  [\bI_{d^{2r}} \otimes (\vec^\top \bI_d)^{\otimes j}] \S_{d,2r+2j} (\vec \bI_d)^{\otimes r+j}$$
where $\gamma_{d,2r+2j} = {\pi^{d/2} (2r+2j-1)!!/ \{2^{r+j}\Gamma(d/2+r+j+1)\}}$.
\end{theorem}

The family of kernels obtained in Theorem~\ref{thm:beta} differs from the family of optimal kernels of \citet{Mu84}, though both families are based on $p$th beta kernels. These optimal higher-order kernels, as their name suggests, possess a minimal MISE with respect to the derivatives of $f$. The $k$th order $p$th \citeauthor{Mu84} kernel is $K_{k}(x; p) = q_{k-2}(x) K_2(x;p)$ where $q_{k-2}(x)$ is a $(k-2)$th degree polynomial in $x$. So the \citeauthor{Mu84} kernel is a $(2p+k-2)$th degree polynomial, which grows as the kernel order $k$ increases, when $p$ is fixed. In contrast, the $k$th order kernel from Theorem~\ref{thm:beta} remains a $(2p)$th degree polynomial for all $k$. Although they do not have the MISE optimality properties of the \citeauthor{Mu84} kernels, they are simpler to analyze and compute. Furthermore, it is not clear if a closed form solution exists for the $q_{k-2}(\bx)$ polynomial in the multivariate MISE optimization for \citeauthor{Mu84} kernels.

As a corollary, the $p$th beta-based kernels of orders $k=4, 6$ obtained from Theorem \ref{thm:beta} are
\begin{align*}
	K_4(\bx)&=c_p \sum_{j=0}^p (-1)^j \binom{p}{j} (d/2+j+1) (\bx^\top\bx)^j\indi{\bx^\top \bx \leq 1}, \ p\geq 2\\
	K_6(\bx)&= \frac{c_p}{2} \sum_{j=0}^p (-1)^j \binom{p}{j} (d/2+j+1) (d/2+j+2) (\bx^\top\bx)^j\indi{\bx^\top \bx \leq 1}, \ p\geq 3.
\end{align*}

On the other hand, the $k$th order twicing beta-based kernel does not have a simpler form than asserted in Theorem~\ref{thm:twicing} since the self-convolutions of beta kernels have no concise closed forms.

\subsection{Gaussian-based higher-order kernels}

When $K_2$ is the standard Gaussian kernel $\phi(\bx)=(2\pi)^{-d/2}\exp(-\frac12\bx^\top\bx)$, considerable simplification is obtained due to its special properties. Since it is infinitely differentiable, it poses no problems for constructing a kernel of any kernel order.

When derivatives come into play, recall that the vectorized derivatives of the Gaussian kernel can be explicitly expressed via vector Hermite polynomials. \cite{Hol96a} showed that $\D^{\otimes j}\phi(\bx)=(-1)^j\phi(\bx)\Herm_j(\bx)$, where
$\Herm_j(\bx)=j! \S_{d,j}\sum_{\ell=0}^{\lfloor j/2\rfloor}h_{j,\ell}\big\{\bx^{\otimes j-2\ell}\otimes(\vec\bI_d)^{\otimes \ell}\big\}$
is the $d$-variate vector Hermite polynomial of order $j$, with $h_{j,\ell}=(-1)^\ell/\{\ell!(j-2\ell)!2^\ell\}$.
So it follows that $(\bx^{\otimes j})^\top\D^{\otimes j}\phi(\bx)=(-1)^jj!\sum_{\ell=0}^{\lfloor j/2\rfloor}h_{j,\ell}(\bx^\top\bx)^{j-\ell}\phi(\bx),$ which shows that,  for the Gaussian kernel, the constructions of a higher-order kernel based on the three approaches for the polynomial multiple, derivative, or polynomial multiple of a derivative of the base kernel, all lead to the same $k$th order kernel $G_k$, albeit expressed in different equivalent forms. For instance, \citet{WS90} showed that the closed form for the univariate $G_k$ admits the following two alternative expressions:
\begin{equation}
G_{k} (x)
= \sum_{j=0}^{r-1} \frac{(-1)^j 2^{j-2r+1} (2r)!}{r! (2j +1)! (r-j-1)!} x^{2j} \phi(x)
= \sum_{j=0}^{r-1} \frac{(-1)^j}{j!2^j} \phi^{(2j)} (x).
\label{eq:gaussian}
\end{equation}

Finding the multivariate versions of the forms in (\ref{eq:gaussian}) is challenging, since they involve products of monomials in $\bx$ and the derivatives of $\phi(\bx)$.
The recently introduced vectorized derivatives framework \citep{CD21} facilitates the establishment of the multivariate analogue of \eqref{eq:gaussian}, as shown in the following theorem.

\begin{theorem}
\label{thm:gaussian}
The polynomial-multiple and derivative forms of the Gaussian-based kernel of order $k=2r$ are
\begin{align*}
G_{k}(\bx)
&= \frac{1}{(r-1)!2^{r-1}}\sum_{j=0}^{r-1} (-1)^j\binom{r-1}{j}\frac{(d+2r-2)!!}{(d+2j)!!}
(\bx^\top \bx)^{j} \phi(\bx)\\
&= \sum_{j=0}^{r-1}\frac{(-1)^j}{j!2^j}(\vec^\top\bI_d)^{\otimes j}\D^{\otimes 2j}\phi(\bx).
\end{align*}
The $k$th moment of $G_{k}$ is $ \bmu_{k} (G_{k}) = (-1)^{r+1} (2r-1)!! \S_{d,2r} (\vec \bI_d)^{\otimes r}$.
\end{theorem}

The first polynomial-multiple form provides the most practical expression, since no further derivative calculation is needed for its use. Moreover, for $d=1$ the expressions for the coefficients reduce to the known formulas for the univariate case. Regarding the derivative form, it is remarkable that the coefficients are exactly the same for all $d$, and that only certain partial derivatives of $\phi$ are involved. For instance, the Gaussian-based kernels of orders $k=4, 6$ obtained from Theorem \ref{thm:gaussian} are
\begin{align*}
	G_4(\bx)&=\frac12(d+2-\bx^\top\bx)\phi(\bx),\\
	G_6(\bx)&=\frac18\{(d+4)(d+2) -2 (d+4)\,\bx^\top\bx+(\bx^\top\bx)^2\}\phi(\bx).
\end{align*}

On the other hand, the self-convolution of $\phi$ is a Gaussian kernel with variance $2\bI_d$, i.e. $(\phi * \phi) (\bx) = \phi_{2\bI_d} (\bx)$. By induction, we have that the $j$-fold self-convolution is $\phi^{*j}(\bx) = \phi_{j\bI_d} (\bx)$. From Theorem~\ref{thm:twicing}, the twicing Gaussian-based kernel of order $k=2r$ is $\widetilde G_{k} (\bx) =  \sum_{j=1}^{r} (-1)^{j+1} \binom{r}{j} \phi_{j\bI_d}(\bx)$, with
$k$th moment $\bmu_k({\widetilde G_{k}}) = (-1)^{r+1} (2r)! 2^{-r} \S_{d,2r} \bmu_2(\phi)^{\otimes r} = (-1)^{r+1} (2r)! 2^{-r} \S_{d,2r} (\vec \bI_d)^{\otimes r}$.

In order to compare both Gaussian-based constructions we explore the asymptotic MISE of kernel density derivative estimators using these two alternatives in Section \ref{sec:amise} of the Supplementary Material. In all the scenarios that we examine, $G_{k}$ achieves a smaller asymptotic error than $\widetilde G_{k}$, so we focus on the former in the rest of the paper.

\section{Reference-distribution bandwidth selection}\label{sec:nm_bandwidths}

Developing sophisticated bandwidth selection techniques for higher-order kernels is a difficult open research problem. We propose a first approach where the bandwidth is selected in an optimal way with respect to a reference parametric model. Two basic models are considered here: a normal distribution and a normal mixture distribution.

The optimal bandwidth can be determined in terms of either the asymptotic or the exact MISE. To obtain an explicit expression for the AMISE in \eqref{eq:AMISE} for the Gaussian case we need to introduce the functionals $\nu_{r,s}(\mat A,\mat B)$. For two symmetric matrices $\mat A,\mat B$ we define $\nu_{r,s}(\mat A,\mat B)=\mathbb E\{(\bZ^\top\mat A\bZ)^r(\bZ^\top\mat B\bZ)^s\}$, where $\bZ$ is a $d$-variate standard normal random vector; as a particular case, denote $\nu_r(\bA)=\nu_{r,0}(\bA,\bI_d)$. Explicit formulas for these functionals can be found in \citet{Hol96b}.

\begin{theorem}\label{thm:normal}
Let $K$ be a Gaussian-based kernel of order $k=2r$ and $f=\phi_\bSigma$. Then, the AMISE of the kernel estimator of the $s$th density derivative can be written as
\begin{align*}
{\rm AMISE} \{ \D^{\otimes s} \hat{f} (\cdot; \bH) \}
&=2^{-(d+s)}\pi^{-d/2}\big\{C_{d,r,s}n^{-1} |\bH|^{-1/2}\nu_s(\bH^{-1})\\
&\quad+D_r16^{-r}|\bSigma|^{-1/2}\nu_{s,2r}(\bSigma^{-1},\bSigma^{-1/2}\bH\bSigma^{-1/2})\big\},
\end{align*}
where
\begin{align*}
C_{d,r,s}=  \begin{cases}
\sum_{j,j'=0}^{r-1}{a_{d,j+j',s}}/(j!j'!4^{j+j'}), & K=G_k \\
\sum_{j,j'=1}^{r} (-1)^{j+j'} \binom{r}{j} \binom{r}{j'} \big(\frac2{j+j'}\big)^{d/2+s}, & K=\widetilde G_{k}\end{cases}\text{ and }
D_r=  \begin{cases}(r!)^{-2}, & K=G_k \\
1, & K=\widetilde G_k\end{cases},
\end{align*}
with $a_{d,p,q}=\prod_{m=0}^{p-1}(d+2q+2m)$.

The minimizer of the AMISE is given by
    \begin{equation}\label{eq:HAMISE}
\bH_{\rm AMISE}=\bigg\{\frac{(d+2s)16^rC_{d,r,s}}{4r\,a_{d,2r,s}D_r}\bigg\}^{2/(d+2s+4r)}\bSigma n^{-2/(d+2s+4r)},
\end{equation}
    resulting in
\begin{align*}
\min_{\bH}{\rm AMISE} \{ \D^{\otimes s} \hat{f} (\cdot; \bH) \}
&=\frac{d+2s+4r}{2^{d+s+1}\pi^{d/2}}\bigg[\bigg\{\frac{2a_{d,2r,s}D_r}{(d+2s)16^r}\bigg\}^{s+d/2}\bigg(\frac{C_{d,r,s}}{2r}\bigg)^{2r}\bigg]^{2/(d+2s+4r)}\nonumber\\
&\quad\times|\bSigma|^{-1/2}\nu_s(\bSigma^{-1})n^{-4r/(d+2s+4r)}.\label{eq:minAMISE}
\end{align*}
\end{theorem}

For the normal case, Theorem~\ref{thm:normal} shows that the AMISE-optimal bandwidth has a closed form \eqref{eq:HAMISE}. This is useful to propose a normal-scale bandwidth for the estimation of the $s$th derivative of the density using a Gaussian-based kernel of order $k=2r$. The normal-scale rule $\hat\bH_{\rm NS}$ is obtained by replacing $\bSigma$ with an estimator $\hat\bSigma$ in \eqref{eq:HAMISE}.

The main advantage of the normal-scale rule is that it is straightforward to compute, but it has two main disadvantages. First, it is only adequate for Gaussian-like distributions and usually oversmooths for more complex distribution models. Second, it is an AMISE-based choice, and this asymptotic approximation deteriorates with the dimension $d$ \citep[][Remark 5]{DH05}.

To overcome these two limitations we propose an alternative, in which the reference distribution is a normal mixture and the MISE criterion is optimized. To carry out this strategy, we first derive an expression for the exact MISE of a kernel density derivative estimator using the Gaussian-based kernel $K=G_{2r}$ when the target density is a normal mixture.

\begin{theorem}\label{thm:exactMISE}
    Let $K=G_{2r}$ and $f(\bx)=\sum_{\ell=1}^Lw_\ell\phi_{\bSigma_\ell}(\bx-\bmu_\ell)$. Then, the MISE of the kernel estimator of the $s$th density derivative can be written as
    \begin{align*}
        \MISE \{ \D^{\otimes s} \hat{f} (\cdot; \bH) \} &=
        \mathcal U_s(\bH;0,0)+2^{-(d+s)}\pi^{-d/2}C_{d,r,s}n^{-1} |\bH|^{-1/2}\nu_s(\bH^{-1})\\
       &\quad+(1-n^{-1})\sum_{p,q=0}^{r-1}\frac{(-1)^{p+q}}{p!q!2^{p+q}}\mathcal U_s(\bH;p+q,2)-2\sum_{p=0}^{r-1}\frac{(-1)^p}{p!2^p}\mathcal U_s(\bH;p,1),
    \end{align*}
where
$$\mathcal U_s(\bH;p,a)=(-1)^s\sum_{\ell,\ell'=1}^Lw_\ell w_{\ell'}\{(\vec^\top\bH)^{\otimes p}\otimes(\vec^\top\bI_{d})^{\otimes s}\}\D^{\otimes 2p+ 2s}\phi_{a\bH+\bSigma_\ell+\bSigma_{\ell'}}(\bmu_\ell-\bmu_{\ell'}).$$
\end{theorem}

Several previous results in the literature correspond to particular cases of Theorem \ref{thm:exactMISE}. For example, Theorem 2.1 in \cite{MW92} concerns arbitrary $r$ with $d=1$ and $s=0$, Theorem 1 in \cite{WJ93} deals with arbitrary $d$, $s=0$ and $r=1$, and Theorem 7 in \cite{CDW11} covers the case of arbitrary $d$ and $s$ with $r=1$.

Based on Theorem \ref{thm:exactMISE} we propose an alternative bandwidth selector $\hat\bH_{\rm NM}$, which is the minimizer of the MISE criterion for a normal mixture distribution with estimated parameters. This minimizer does not admit an explicit form and has to be found numerically, but results in a more sophisticated parametric reference employed as a pilot step before applying the fully nonparametric kernel estimator.

\section{Discussion}\label{sec:discussion}

The empty space phenomenon unavoidably causes an increase of the variance of kernel smoothers with higher-dimensional data. If the bias is maintained at the same level as in the univariate case, this results in the curse of dimensionality. To counteract this effect we propose to employ higher-order multivariate kernels to reduce the bias of kernel density derivative estimators. By choosing a dimension-dependent kernel order we are able to obtain asymptotic convergence rates that do not depend on the data dimension and behave the same as for the base case of estimating a univariate density with a second-order kernel. The trade-off is a smoothness requirement that grows with the dimension.

{By quantifying the curse of dimensionality via the equivalent sample size that is required in higher dimensions to estimate a density with the same accuracy as in the univariate base case, we show that our strategy based on dimension-dependent higher-order kernels attenuates the curse of dimensionality under these increasing smoothness assumptions.}
This greatly widens the scope of application of kernel smoothers for higher-dimensional data, and we demonstrate the applicability of our proposed strategy for density estimation and mean shift clustering.

Several questions remain open. The normal-mixture reference selectors proposed here are a preliminary step; data-driven bandwidth selectors for higher-order kernels, and the analysis of their behavior as the data dimension grows, are still needed. Higher-order kernel estimates can be negative, so their most natural applications are density derivative estimation, mode and mean shift clustering, density ridges and curvature. For higher-order mean shift, we have explored empirically its clustering accuracy, but its global convergence deserves further study. Finally, the vectorized framework used here to construct the kernels could also be applied to other kernel smoothers, such as local polynomial regression, where the same dimension-dependent choice of kernel order could be investigated.

\bigskip
{\bf Acknowledgments.} The first author was partially supported by grants PID2023-148081NB-I00 and PID2024-158399NB-I00 from the Spanish Ministerio de Ciencia, Innovaci\'on y Universidades. We are also grateful to Professor Antonio Cuevas for some valuable advice on parts of this research.

\bibliographystyle{apalike}

\newpage

\title{Supplementary material for ``Defying the curse of dimensionality with multivariate higher-order kernel smoothers''}
\author{Jos\'e E. Chac\'on$^{1}$ and Tarn Duong$^{2}$}
\footnotetext[1]{Departamento de
Matem\'aticas, Universidad de Extremadura, E-06006 Badajoz, Spain. E-mail: {\tt jechacon@unex.es}}
\footnotetext[2]{Paris, France. Email: {\tt tarn.duong@gmail.com}}

\maketitle

\begin{abstract}
\noindent The proofs of all the theorems in the main paper, together with the supporting lemmas are given in Section \ref{sec:proof}, which also provides exact expressions for the mean squared error at the origin and for the integrated squared error of the higher-order Gaussian-based kernel density estimators, needed for the numerical studies. In addition, we give explicit formulas for the kernels of orders four and six in Section~\ref{sec:K4K6}, and compare the asymptotic performance of the two families of Gaussian-based higher-order kernels in Section~\ref{sec:amise}. Finally, Section \ref{sec:numerical} contains additional numerical results: equivalent sample sizes based on the root coefficient of variation, and a simulation study for normal mixture densities.
\end{abstract}

\appendix

\setcounter{theorem}{0}
\renewcommand{\thetheorem}{S\arabic{theorem}}

\setcounter{lemma}{0}
\renewcommand{\thelemma}{S\arabic{lemma}}

\setcounter{section}{0}
\renewcommand{\thesection}{S\arabic{section}}

\section{Proofs} \label{sec:proof}

\subsection{Proof of Theorem \ref{thm:scalar}}

\begin{proof}[Proof of Theorem \ref{thm:scalar}]
	Consider the change of variables to polar coordinates $\bx=t\bm\xi$, where $t=\|\bx\|\geq0$ and $\bm\xi\in\mathbb S^{d-1}$. Then, $\diff\bx=t^{d-1}\,\diff t\,\diff\bm\xi$ \citep{Fol01} and
	\begin{align*}
		\int_{\mathbb R^d}\bx^{\otimes j}K(\bx)\,\diff\bx=\int_{\mathbb S^{d-1}}\int_{0}^\infty t^j\bm\xi^{\otimes j}\kappa(t)t^{d-1}\,\diff t\,\diff\bm\xi=\omega_{d-1}\bmoment_{d,j}\int_{0}^\infty t^{j+d-1}\kappa(t)\,\diff t.
	\end{align*}
	This gives part {\it(i)}. On the other hand, the same change of variables leads to
	\begin{align*}
		\int_{\mathbb R^d}\|\bx\|^{2s}K(\bx)\,\diff\bx=\int_{\mathbb S^{d-1}}\int_{0}^\infty t^{2s}\kappa(t)t^{d-1}\,\diff t\,\diff\bm\xi=\omega_{d-1}\int_{0}^\infty t^{2s+d-1}\kappa(t)\,\diff t.
	\end{align*}
	The latter, combined with part {\it (i)}, yields part {\it (ii)}.
\end{proof}

\subsection{Proof of Theorem \ref{thm:poly-mult}}

To show Theorem \ref{thm:poly-mult} we first need a generalization of the formula $m_j\big((\bx^\top\bx)K\big)=m_{j+2}(K)$ as noted at the beginning of Section \ref{sec:poly-mult}. That is, it readily follows that $m_j\big((\bx^\top\bx)^\ell K\big)=m_{j+2\ell}(K)$ by induction.

\begin{proof}[Proof of Theorem~\ref{thm:poly-mult}]
	To prove the first part note that, due to Theorem \ref{thm:scalar}, it suffices to verify the scalar moments to determine the order of the kernel $K_k$ in \eqref{eq:rec-poly-mult}, since it is spherically symmetric. The zeroth order moment of $K_k$ is
	$$m_0(K_k)=(\alpha_r+\beta_r)^{-1}\{\alpha_r-m_2(K_{k-2})+\beta_r\}=1,$$
	where we used that $m_2(K_{k-2})=0$, because $k-2\geq4$. Since inductively, $K_{k-2}$ and $K_{k-4}$ are spherically symmetric kernels of orders $k-2=2(r-1)$ and $k-4=2(r-2)$, respectively, it automatically follows that $m_{2j}(K_k)=0$ for $j=1,2,\dots,r-3$. For $j=r-2$ we have
	\begin{align*}
		m_{k-4}(K_k)&=(\alpha_r+\beta_r)^{-1}\{\alpha_rm_{k-4}(K_{k-2})-m_{k-2}(K_{k-2})+\beta_rm_{k-4}(K_{k-4})\}\\
		&=(\alpha_r+\beta_r)^{-1}\bigg\{-m_{k-2}(K_{k-2})+\dfrac{m_{k-2}(K_{k-2})}{m_{k-4}(K_{k-4})}m_{k-4}(K_{k-4})\bigg\}=0,
	\end{align*}
	where we used that $m_{k-4}(K_{k-2})=0$, because $K_{k-2}$ is of order $k-2$. For $j=r-1$ we have
		\begin{align*}
		m_{k-2}(K_k)&=(\alpha_r+\beta_r)^{-1}\{\alpha_rm_{k-2}(K_{k-2})-m_{k}(K_{k-2})+\beta_rm_{k-2}(K_{k-4})\}\\
		&=(\alpha_r+\beta_r)^{-1}\bigg[\bigg\{\dfrac{m_{k}(K_{k-2})}{m_{k-2}(K_{k-2})}-\dfrac{m_{k-2}(K_{k-4})}{m_{k-4}(K_{k-4})}\bigg\}m_{k-2}(K_{k-2})-m_{k}(K_{k-2})\\
		&\quad+\dfrac{m_{k-2}(K_{k-2})}{m_{k-4}(K_{k-4})}m_{k-2}(K_{k-4})\bigg]=0.
	\end{align*}
	This shows that $K_k$ is a kernel of order $k$.

	For the second part, consider the polynomial multiple $K_k(\bx)=\sum_{\ell=0}^{r-1}c_\ell(\bx^\top\bx)^\ell K_2(\bx)$ of a second-order kernel $K_2$. That function is spherically symmetric, so for $K_k$ to be a kernel of order $k$ it is necessary that $m_0(K_k)=1$ and $m_{2j}(K_k)=0$ for $j=1,\dots,r-1$. Using the aforementioned generalization we have $m_{2j}(K_k)=\sum_{\ell=0}^{r-1}c_\ell m_{2j+2\ell}(K_2)$, so the vector of coefficients $\bm c$ must satisfy ${\mat M}_r\bm c=(1,0,\dots,0),$ where $\mat M_r\in\mathcal M_{r\times r}$ is the Hankel matrix in the statement of the theorem. This has one and only one solution if and only if ${\mat M}_r$ is invertible, and this solution is $\bm c=\mat M_r^{-1}(1,0,\dots,0)$, i.e., the first column of $\mat M_r^{-1}$.
	The $k$th scalar moment of $K_k$ is $m_k(K_k)=\sum_{\ell=0}^{r-1}c_\ell m_{k+2\ell}(K_2)=\bm d^\top\bm c$, where $\bm d=\big(m_{k}(K_2),\dots,m_{2k-2}(K_2)\big)$.
\end{proof}

\subsection{Proof of Theorem \ref{thm:deriv}}

To show Theorem \ref{thm:deriv} it is necessary to obtain the moments of a function of the form $L(\bx)={\bm v}^\top\D^{\otimes s}K(\bx)$, where $s=2r$, $K$ is a kernel and ${\bm v}\in\mathbb R^{d^s}$. This is done in Lemma~\ref{lem:mom-deriv-mult}. For the proof, recall that, from \cite{CD21}, for $s>j$ we have $\D^{\otimes s}(\bx^{\otimes j})=\mathbf 0$ and, after some further elaboration, for $s=1,2,\dots,j$ we have $\D^{\otimes s}(\bx^{\otimes j})=\frac{j!}{(j-s)!}(\S_{d,j}\otimes\bI_{d^s})(\bx^{\otimes j-s}\otimes\vec\bI_{d^{s}})\in\mathbb R^{d^{s+j}}$.

\begin{lemma}\label{lem:mom-deriv-mult}
  	Let $K$ be a kernel such that all its partial derivatives up to order $s=2r$ and their polynomial multiples are integrable and vanish at infinity, and let $L(\bx)={\bm v}^\top\D^{\otimes s}K(\bx)$ with $\bm v\in\mathbb R^{d^s}$. Then, $\bmu_{j}(L)={\mathbf 0}$ for $0\leq j<s$ and $\bmu_j(L)=\frac{j!}{(j-s)!}\S_{d,j}\{\bmu_{j-s}(K)\otimes\bm v\}$ for $j\geq s$; in particular, $\bmu_s(L)=s!\S_{d,s}\bm v$. If, moreover, $K$ is spherically symmetric and ${\bm v}=(\vec\bI_d)^{\otimes r}$, then $L$ is also spherically symmetric and its scalar moments are $m_{2j}(L)=\frac{(2j)!}{(2j-2r)!}\frac{\vartheta_{d,2j-2r}}{\vartheta_{d,2j}}m_{2j-2r}(K)$ for $j\geq r$; in particular, $m_{2r}(L)=(2r)!/\vartheta_{d,2r}$.
\end{lemma}

\begin{proof}[Proof of Lemma~\ref{lem:mom-deriv-mult}]
	Notice that we can write
	\begin{align*}
		\bmu_j(L)=\int_{\mathbb R^d}\bx^{\otimes j}\big\{{\bm v}^\top\D^{\otimes s}K(\bx)\big\}\diff\bx=(\bI_{d^j}\otimes{\bm v}^\top)\int_{\mathbb R^d}\bx^{\otimes j} \otimes\D^{\otimes s}K(\bx)\diff\bx.
	\end{align*}
	Then, a coordinate-wise application of the integration by parts formula allows transferring the $s$th derivative from $K$ to $\bx^{\otimes j}$ in the last integral, so that, recalling that $s$ is even,
	$\bmu_j(L)=(\bI_{d^j}\otimes{\bm v}^\top)\int_{\mathbb R^d}\D^{\otimes s}(\bx^{\otimes j}) K(\bx) \,\diff\bx$.
	Therefore, taking into account the aforementioned derivative of $\bx^{\otimes j}$ we obtain $\bmu_j(L)=\mathbf{0}$ for $0\leq j <s$ and
	\begin{align*}
		\bmu_j(L)&=\frac{j!}{(j-s)!}(\bI_{d^j}\otimes{\bm v}^\top)(\S_{d,j}\otimes \bI_{d^s})\{\bmu_{j-s}(K)\otimes\vec\bI_{d^{s}}\}\\
		&=\frac{j!}{(j-s)!}(\S_{d,j}\otimes {\bm v}^\top)\{\bmu_{j-s}(K)\otimes\vec\bI_{d^{s}}\}\\
        &=\frac{j!}{(j-s)!}\S_{d,j} [ \bmu_{j-s}(K) \otimes \{(\bI_{d^s} \otimes {\bm v}^\top)(\vec\bI_{d^s})\} ] \\
         &=\frac{j!}{(j-s)!}\S_{d,j}\{\bmu_{j-s}(K)\otimes\bm v\}
	\end{align*}
	 for $j\geq s$.

When $K$ is spherically symmetric and ${\bm v}=(\vec\bI_d)^{\otimes r}$, the spherical symmetry of $L$ follows from $L(\bx)=\Delta^r K(\bx)$, where $\Delta=(\vec^\top\bI_d)\D^{\otimes 2}=\D^\top\D=\sum_{i=1}^d\partial^2/(\partial x_i^2)$ denotes the Laplacian operator.
For the scalar moments, combining the previous formula with Theorem~\ref{thm:scalar} and Lemma~\ref{lem:moments} below, we have
\begin{align*}
	m_{2j}(L)&=(\vec^\top\bI_d)^{\otimes j}\bmu_{2j}(L)=\frac{(2j)!}{(2j-2r)!}(\vec^\top\bI_d)^{\otimes j}\S_{d,2j}\{\bmu_{2j-2r}(K)\otimes\bm v\}\\
	&=\frac{(2j)!}{(2j-2r)!}(\vec^\top\bI_d)^{\otimes j}\S_{d,2j}\{[m_{2j-2r}(K)\vartheta_{d,2j-2r}\S_{d,2j-2r}(\vec\bI_d)^{\otimes j-r}]\otimes(\vec\bI_d)^{\otimes r}\}\\
	&=\frac{(2j)!}{(2j-2r)!}m_{2j-2r}(K)\vartheta_{d,2j-2r}(\vec^\top\bI_d)^{\otimes j}\S_{d,2j}(\vec\bI_d)^{\otimes j}\\
	&=\frac{(2j)!}{(2j-2r)!}m_{2j-2r}(K)\vartheta_{d,2j-2r}/\vartheta_{d,2j},
\end{align*}
thus concluding the proof.
\end{proof}

\begin{proof}[Proof of Theorem \ref{thm:deriv}]
	Consider $K_{k} (\bx) = K_{k-2}(\bx)-\frac{1}{(k-2)!}\bmu_{k-2}(K_{k-2})^\top\D^{\otimes k-2}K_{2}(\bx)$  where $K_2,K_{k-2}$ are kernels of order $2$ and $k-2$, respectively. Using the previous lemma we have $\mu_0(K_k)=\mu_0(K_{k-2})+0=1$. For $1\leq j <k-2$ the $j$th moment of $K_k$ is zero, for the first term because it is a kernel of order $k-2$ and for the second term due to the previous lemma. Finally, the $(k-2)$th moment is
	\begin{align*}
		\bmu_{k-2}(K_k)&=\bmu_{k-2}(K_{k-2})-\frac1{(k-2)!}\bmu_{k-2}\big\{\bmu_{k-2}(K_{k-2})^\top\D^{\otimes k-2}K_{2}\big\}\\
		&=\bmu_{k-2}(K_{k-2})-\frac1{(k-2)!}(k-2)!\S_{d,k-2}\bmu_{k-2}(K_{k-2})\\
		&=\bmu_{k-2}(K_{k-2})-\bmu_{k-2}(K_{k-2})=\mathbf 0,
	\end{align*}
	using again the previous lemma and the fact that $\S_{d,k-2}\bx^{\otimes k-2}=\bx^{\otimes k-2}$. This shows that the recurrence formula is correct.

	The non-recursive formula $K_k(\bx)=K_2(\bx)-\sum_{j=1}^{r-1}\frac{1}{(2j)!}\bmu_{2j}(K_{2j})^\top\D^{\otimes 2j}K_2(\bx)$ with $k=2r$ follows immediately by induction on $r$, together with the application of the recurrence relation. The key to the practical application of this formula is that the moments $\bmu_{2j}(K_{2j})$ of the lower order kernels can be computed. The goal is to express these moments in terms of the moments of $K_2$.

	To do so, first use Theorem \ref{thm:scalar} to write $\bmu_{2j}(K_{2j})=m_{2j}(K_{2j})\vartheta_{d,2j}\S_{d,2j}(\vec\bI_d)^{\otimes j}$, so that $K_k(\bx)=K_2(\bx)-\sum_{j=1}^{r-1}\frac{\vartheta_{d,2j}}{(2j)!}m_{2j}(K_{2j})L_j(\bx)$, where $L_j(\bx)=(\vec^\top\bI_d)^{\otimes j}\D^{\otimes 2j}K_2(\bx)$. Using the previous lemma, this gives
	\begin{align*}
		m_{2r}(K_{2r})&=m_{2r}(K_2)-\sum_{j=1}^{r-1}\frac{\vartheta_{d,2j}}{(2j)!}m_{2j}(K_{2j})m_{2r}(L_j)\\
		&=m_{2r}(K_2)-\sum_{j=1}^{r-1}\frac{\vartheta_{d,2j}}{(2j)!}m_{2j}(K_{2j})\frac{(2r)!}{(2r-2j)!}\frac{\vartheta_{d,2r-2j}}{\vartheta_{d,2r}}m_{2r-2j}(K_2).
	\end{align*}
	Multiplying by $\vartheta_{d,2r}/(2r)!$ and rearranging we obtain $\upsilon_r=\sum_{j=1}^{r}\alpha_j\upsilon_{r-j}$ for $r=1,2,\ldots$, where $\upsilon_j=\vartheta_{d,2j}m_{2j}(K_2)/(2j)!$ and $\alpha_j=\vartheta_{d,2j}m_{2j}(K_{2j})/(2j)!$. Hence, the goal becomes expressing the $\alpha_j$ solely in terms of the $\upsilon_j$. We can view the equations $\upsilon_\ell=\sum_{j=1}^{\ell}\alpha_j\upsilon_{\ell-j}$, $\ell=1,2,\dots,r$ as a system of $r$ linear equations with unknowns $\alpha_1,\dots,\alpha_r$, which can be written in matrix form as $\mat C\bm\alpha=\bm\upsilon$, where
	$$\mat C=\begin{bmatrix}
		1&0&0&\dots&0\\
		\upsilon_1&1&0&\dots&0\\
		\upsilon_2&\upsilon_1&1&\dots&0\\
		\vdots&\vdots&\vdots&\ddots&\vdots\\
		\upsilon_{r-1}&\upsilon_{r-2}&\upsilon_{r-3}&\dots&1
	\end{bmatrix},\ \bm\alpha=
\begin{bmatrix}
	\alpha_1\\\alpha_2\\\alpha_3\\\vdots\\\alpha_r
\end{bmatrix},\,\bm\upsilon=
\begin{bmatrix}
	\upsilon_1\\\upsilon_2\\\upsilon_3\\\vdots\\\upsilon_r
\end{bmatrix}
	$$
	(here we used $\upsilon_0=1$). Notice that $|\mat C|=1$, so by Cramer's rule the $r$th entry of the solution vector $\bm\alpha$ is $\alpha_r=|\mat C_r|$, where $\mat C_r$ is the matrix obtained by replacing the $r$th column of $\mat C$ with $\bm\upsilon$. Moving the $r$th column of $\mat C_r$ to the first column (involving $r-1$ column swaps) we obtain the matrix $\mat \Upsilon_r$ in the theorem statement, so $\alpha_r=(-1)^{r-1}|\mat \Upsilon_r|$. Finally, note that $m_{2r}(K_{2r})=(2r)!\alpha_r/\vartheta_{d,2r}$, which eventually gives the desired formula.

	For the second direct construction from a kernel $K_2$ of order 2, we proceed by induction on $r$. For $r=2$, the recurrence formula gives $K_4(\bx)=K_2(\bx)-\frac{1}{2!}\bmu_2(K_2)^\top\D^{\otimes 2}K_2(\bx)$. This can be alternatively written as $K_4(\bx)=c_0K_2(\bx)+{\bm c}_1^\top\D^{\otimes 2}K_2(\bx)$, where $c_0=1$ and ${\bm c}_1=-\frac1{2!}\bmu_2(K_2)=-\frac1{2!}c_0\otimes\bmu_2(K_2)$, so that the vector coefficients do satisfy the recursive relation announced in \eqref{eq:deriv-coef}.
	Next, suppose that the result holds for $r-1$ and we prove that it holds for $r$. Thus, the induction hypothesis is $K_{k-2}(\bx)=\sum_{j=0}^{r-2}{\bm c}_j^\top \D^{\otimes 2j}K_2(\bx)$, where the vector coefficients satisfy $c_0=1$ and $\bm c_j=-\sum_{\ell=0}^{j-1}\frac{1}{(2j-2\ell)!}\bm c_\ell\otimes\bmu_{2j-2\ell}(K_2)$ for $j=1,2,\dots,r-2$. Combining this induction hypothesis with the recurrence formula we obtain
	\begin{align*}
		K_k(\bx)&= K_{k-2}(\bx)-\frac{1}{(k-2)!}\bmu_{k-2}(K_{k-2})^\top\D^{\otimes k-2}K_{2}(\bx)\\
		&=\sum_{j=0}^{r-2}{\bm c}_j^\top \D^{\otimes 2j}K_2(\bx)-\frac{1}{(k-2)!}\sum_{j=0}^{r-2}\bmu_{k-2}(L_j)^\top\D^{\otimes k-2}K_2(\bx),
	\end{align*}
	where now $L_j(\bx)={\bm c}_j^\top \D^{\otimes 2j}K_2(\bx)$. The coefficients ${\bm c}_j$ for $j=0,1,\dots,r-2$ satisfy \eqref{eq:deriv-coef} by the induction hypothesis, and we have $\bmu_{k-2}(L_j)=\frac{(k-2)!}{(k-2-2j)!}\S_{d,k-2}\{\bmu_{k-2-2j}(K_2)\otimes \bm c_j\}$ using Lemma \ref{lem:mom-deriv-mult}. The last term of the previous display can be written as $-\sum_{j=0}^{r-2}\frac{1}{(k-2-2j)!}\{\bm c_j\otimes\bmu_{k-2-2j}(K_2)\}^\top\D^{\otimes k-2}K_2(\bx)$. This shows that the vector coefficient $\bm c_{r-1}$ that multiplies $\D^{\otimes k-2}K_2(\bx)$ also satisfies \eqref{eq:deriv-coef}, as desired.
\end{proof}

\subsection{Proof of Theorem \ref{thm:iter-deriv}}

The proof of Theorem \ref{thm:iter-deriv} requires Lemma~\ref{lem:iter-deriv} which computes the values of
integrals of products of powers of $\bx$ and the gradient of $K(\bx)$.

\begin{lemma}
	\label{lem:iter-deriv}
	If the kernel $K$ is such that $\bx^{\otimes j+1}K(\bx)$ vanishes as $\|\bx\|\to\infty$, then
	$$\int_{\mathbb R^d}\bx^{\otimes j}\bx^\top\D K(\bx) \, \diff\bx=-(j+d) \bmu_j(K).$$
\end{lemma}

\begin{proof}[Proof of Lemma~\ref{lem:iter-deriv}]
	We begin with the differential
	\begin{align*}
		\diff\{\bx^{\otimes j+1}K(\bx)\}&=(\diff\bx^{\otimes j+1})K(\bx)+\bx^{\otimes j+1}\{\diff K(\bx)\}\\
		&=K(\bx){\bm\Lambda}_{d,j+1}\big(\bx^{\otimes j}\otimes\bI_d\big)\diff\bx+\bx^{\otimes j+1}\D K(\bx)^\top\diff\bx
	\end{align*}
	where $\bm\Lambda_{d,j+1}=\sum_{i=1}^{j+1}\bK_{d^{i},d^{j+1-i}}\in\mathcal M_{d^{j+1}\times d^{j+1}}$ and $\bK_{m,n}\in\mathcal M_{(mn)\times (mn)}$ denotes the commutation matrix. This yields
	$$\int_{\mathbb R^d}\bx^{\otimes j+1}\D K(\bx)^\top\diff\bx=-{\bm\Lambda}_{d,j+1}\int_{\mathbb R^d}\big(\bx^{\otimes j}\otimes\bI_d\big)K(\bx) \, \diff\bx=-{\bm\Lambda}_{d,j+1}\{ \bmu_j(K)\otimes\bI_d\}.$$
	Now, $\bx^{\otimes j}\bx^\top\D K(\bx)=\{(\vec^\top\bI_d)\otimes\bI_{d^j}\}\vec\big\{\bx^{\otimes j+1}\D K(\bx)^\top\big\}$, so
	\begin{align*}
		\int_{\mathbb R^d}\bx^{\otimes j}\bx^\top\D K(\bx)\diff\bx&=-\{(\vec^\top\bI_d)\otimes\bI_{d^j}\}\vec\big[{\bm\Lambda}_{d,j+1}\{ \bmu_j(K)\otimes\bI_d\}\big].
	\end{align*}
	Taking into account the definition of $\bm\Lambda_{d,j+1}$, we need to evaluate and sum the terms of the form $\{(\vec^\top\bI_d)\otimes\bI_{d^j}\}\vec\big(\bx^{\otimes i-1}\otimes\bI_d\otimes\bx^{\otimes j+1-i}\big)$ for $i=1,\dots,j+1$. First applying the formula to find the vec of a Kronecker product (twice) and then writing $\bI_d=\sum_{\ell=1}^d\be_\ell\be_\ell^\top$, we obtain
	\begin{align*}
		\vec\big(\bx^{\otimes i-1}\otimes\bI_d\otimes\bx^{\otimes j+1-i}\big)&=(\bK_{d,d^{i-1}}\otimes\bI_{d^{j+2-i}})\big\{\bx^{\otimes i-1}\otimes(\vec\bI_d)\otimes\bx^{\otimes j+1-i}\big\}\\&=\sum_{\ell=1}^d(\bK_{d,d^{i-1}}\otimes\bI_{d^{j+2-i}})\big(\bx^{\otimes i-1}\otimes\be_\ell\otimes\be_\ell\otimes\bx^{\otimes j+1-i}\big)\\
		&=\sum_{\ell=1}^d\big(\be_\ell\otimes\bx^{\otimes i-1}\otimes\be_\ell\otimes\bx^{\otimes j+1-i}\big).
	\end{align*}
	Next, taking into account that $(\vec^\top\bI_d)(\bm a\otimes\bm b)=(\vec^\top\bI_d)\vec(\bm b\bm a^\top)=\tr(\bm b\bm a^\top)=\bm a^\top\bm b$, and that $\be_\ell^\top\bx=x_\ell$ for $\bx=(x_1,\dots,x_d)$, there are two different cases to consider. For $i=2,\dots,j+1$ we have
	\begin{align*}
		\{(\vec^\top\bI_d)&\otimes\bI_{d^j}\}\vec\big(\bx^{\otimes i-1}\otimes\bI_d\otimes\bx^{\otimes j+1-i}\big)\\
        &=\sum_{\ell=1}^d\big(x_\ell\bx^{\otimes i-2}\otimes\be_\ell\otimes\bx^{\otimes j+1-i}\big)
		=\bx^{\otimes i-2}\otimes\Big(\sum_{\ell=1}^dx_\ell\be_\ell\Big)\otimes\bx^{\otimes j+1-i}=\bx^{\otimes j},
	\end{align*}
	since $\bx=\sum_{\ell=1}^dx_\ell\be_\ell$; and for $i=1$ we directly obtain
	$\{(\vec^\top\bI_d)\otimes\bI_{d^j}\}\vec\big(\bI_d\otimes\bx^{\otimes j}\big)=\{(\vec^\top\bI_d)\otimes\bI_{d^j}\}\big\{(\vec\bI_d)\otimes\bx^{\otimes j}\big\}=(\tr\bI_d)\bx^{\otimes j}=d\bx^{\otimes j}$.
	The result follows immediately.
\end{proof}

\begin{proof}[Proof of Theorem~\ref{thm:iter-deriv}]
	From Lemma~\ref{lem:iter-deriv}, we have that the vector moments of $K_{k}$ are
	\begin{align*}
		\bmu_j (K_{k})
		&= \frac{1}{k-2} \bigg\{(k+d-2) \int_{\mathbb{R}^d} \bx^{\otimes j} K_{k-2}(\bx) \, \diff \bx + \int_{\mathbb{R}^d}  \bx^{\otimes j} \bx^\top \D K_{k-2}(\bx) \, \diff \bx \bigg\}\\
		&= \frac{k-2-j}{k-2}  \bmu_j(K_{k-2}).
	\end{align*}
	Since we know the vector moments of $K_{k-2}$, then it is straightforward to compute those for $K_{k}$.
	For $j=0$, $m_0(K_{k}) = 1$ since $m_0(K_{k-2})=1$. For $1 \leq j \leq k-3$, $ \bmu_j (K_{k}) = \bm 0$, since $ \bmu_j(K_{k-2})=\bm 0$. For $j=k-2$, $ \bmu_{k-2}(K_{k})= 0 \cdot  \bmu_{k-2} (K_{k-2}) = \bm 0$, even if $ \bmu_{k-2}(K_{k-2}) \neq \bm 0$. For $j=k-1$, $ \bmu_j (K_{k}) = -1/(k-2)  \bmu_{k-1} (K_{k-2}) = \bm 0$, since $K_{k-2}$ is an even function so $ \bmu_{k-1} (K_{k-2}) = \bm 0$. For $j=k$, $ \bmu_{k} (K_{k}) = -2/(k-2)  \bmu_{k}(K_{k-2}) \neq \bm 0$.
	Furthermore, if we iterate the $k$th moment then
	$$ \bmu_k(K_k) = \frac{-2}{k-2} \cdot \frac{-4}{k-4} \cdots \frac{4-k}{4} \cdot \frac{2-k}{2}  \bmu_k(K_2) = (-1)^{r-1} \bmu_k(K_2) = (-1)^{r-1}m_k(K_2) \bmoment_{d,k}$$
    from Theorem~\ref{thm:scalar}.

	To prove the general formula we proceed by induction on $r$. Note that, for $r=1$,  $K_2(\bx)=c_{1,0}K_2(\bx)$ holds because $c_{1,0}=1$. Then, suppose that the formula holds for $c_{r-1,j}$, $j=0,1,\dots,r-2$, and we prove it for $c_{r,j}$, $j=0,1,\dots,r-1$. Writing $K_{k-2}(\bx)=\sum_{j=0}^{r-2}c_{r-1,j}(\bx^{\otimes j})^\top\D^{\otimes j}K_2(\bx)$ and applying the recurrence relation, using that $\bx^\top\D\{(\bx^{\otimes j})^\top\D^{\otimes j}\}=j(\bx^{\otimes j})^\top\D^{\otimes j}+(\bx^{\otimes j+1})^\top\D^{\otimes j+1}$, we obtain
	\begin{align*}
		K_k(\bx)&=\frac{1}{2r-2}\sum_{j=0}^{r-2}c_{r-1,j}\big[(2r+d-2)(\bx^{\otimes j})^\top\D^{\otimes j}K_2(\bx)+\bx^\top\D\big\{(\bx^{\otimes j})^\top\D^{\otimes j}K_2(\bx)\big\}\big]\\
		&=\frac{1}{2r-2}\sum_{j=0}^{r-2}c_{r-1,j}\big[(2r+d-2)(\bx^{\otimes j})^\top\D^{\otimes j}K_2(\bx)+j(\bx^{\otimes j})^\top\D^{\otimes j}K_2(\bx)\\
		&\quad+(\bx^{\otimes j+1})^\top\D^{\otimes j+1}K_2(\bx)\big]\\
		&=\frac{1}{2r-2}\sum_{j=0}^{r-1}[c_{r-1,j}(2r+d-2+j)+c_{r-1,j-1}](\bx^{\otimes j})^\top\D^{\otimes j}K_2(\bx),
	\end{align*}
	where it is understood that $c_{r-1,-1}=c_{r-1,r-1}=0$ (since those terms do not appear in the non-recursive formula for $K_{k-2}$). Comparing the former representation with $K_k(\bx)=\sum_{j=0}^{r-1}c_{r,j}(\bx^{\otimes j})^\top\D^{\otimes j}K_2(\bx)$, we find that the coefficients satisfy the recurrence relation
	$c_{r,j}=\frac{1}{2r-2}[c_{r-1,j}(2r+d-2+j)+c_{r-1,j-1}]$. The induction hypothesis reads
	$$c_{r-1,j}=\frac{1}{(r-2)!2^{r-2}}\sum_{\ell=0}^j(-1)^{j-\ell}\frac{(d+\ell+2r-4)!!}{\ell!(j-\ell)!(d+\ell)!!}\quad\text{for }j=0,1,\dots,r-2,$$
	and the goal is to show that
	\begin{equation}\label{eq:crj}
	c_{r,j}=\frac{1}{(r-1)!2^{r-1}}\sum_{\ell=0}^j(-1)^{j-\ell}\frac{(d+\ell+2r-2)!!}{\ell!(j-\ell)!(d+\ell)!!} \quad\text{ for }j=0,1,\dots,r-1.
	\end{equation}
	From the induction hypothesis and the recurrence relation for the coefficients, for $j=0,1,\dots,r-2$ we have
	\begin{align*}
		c_{r,j}&=\frac{1}{(r-1)!2^{r-1}}(2r+d-2+j)\sum_{\ell=0}^j(-1)^{j-\ell}\frac{(d+\ell+2r-4)!!}{\ell!(j-\ell)!(d+\ell)!!}\\
		&\quad+\frac{1}{(r-1)!2^{r-1}}\sum_{\ell=0}^{j-1}(-1)^{j-1-\ell}\frac{(d+\ell+2r-4)!!}{\ell!(j-1-\ell)!(d+\ell)!!}\\
		&=\frac{1}{(r-1)!2^{r-1}}\sum_{\ell=0}^j(-1)^{j-\ell}\frac{(d+\ell+2r-4)!!}{\ell!(j-\ell)!(d+\ell)!!}[(2r+d-2+j) - (j-\ell)] \\
		&=\frac{1}{(r-1)!2^{r-1}}\sum_{\ell=0}^j(-1)^{j-\ell}\frac{(d+\ell+2r-2)!!}{\ell!(j-\ell)!(d+\ell)!!},
	\end{align*}
	as desired.	For the second equality we used the fact that $\{(-1)!\}^{-1}=0$ to extend the second sum up to $\ell=j$ and then we factorized $(-1)^{j-1-\ell}/(j-1-\ell)!=-(-1)^{j-\ell}(j-\ell)/(j-\ell)!$.

	It remains to show \eqref{eq:crj} for $j=r-1$. The recurrence relation for the coefficients gives $c_{r,r-1}=c_{r-1,r-2}/\{2(r-1)\}$ so, iterating this and taking into account that $c_{1,0}=1$, it follows that $c_{r,r-1}=1/\{(r-1)!2^{r-1}\}$. Hence, to conclude we verify $T_r=1$ for all $r\in\mathbb N$, where
	$$T_r=\sum_{\ell=0}^{r-1}(-1)^{r-1-\ell}\frac{(d+\ell+2r-2)!!}{\ell!(r-1-\ell)!(d+\ell)!!}
	=\frac{1}{(r-1)!}\sum_{\ell=0}^{r-1}(-1)^{r-1-\ell}\binom{r-1}{\ell}P_{d,r}(\ell),$$
	and $P_{d,r}(\ell)=\prod_{m=1}^{r-1}(d+\ell+2m)$. The second sum in the above equation
    can be recognized as the $(r-1)$th-order finite forward difference of $P_{d,r}$ at 0. So, since $P_{d,r}$ is a polynomial in $\ell$ of degree $r-1$, with leading coefficient 1, the sum equals $(r-1)!$ and, therefore, $T_r=1$, as needed.
\end{proof}

\subsection{Proof of Theorem \ref{thm:twicing}}

The proof of Theorem~\ref{thm:twicing} requires Lemma~\ref{lem:twicing}, which computes the moments of a convolution of two kernels.

\begin{lemma} \label{lem:twicing}
Let $K$ and $L$ be two $d$-variate, spherically symmetric kernels having finite moments of all orders up to $2q$. Then,
$$ \bmu_{2q}(K*L)=\S_{d,2q}\sum_{p=0}^q\binom{2q}{2p} \bmu_{2p}(L)\otimes \bmu_{2q-2p}(K).$$
\end{lemma}

\begin{proof}[Proof of Lemma~\ref{lem:twicing}]
	It suffices to use the change of variables $\bz=\bx-\by$ and the multivariate form of the binomial expansion theorem \citep[][Equation (7.4)]{Hol96a} to obtain
	\begin{align*}
		 \bmu_{2q}(K * L) &= \int_{\mathbb{R}^d} \bx^{\otimes 2q} (K * L) (\bx) \, \diff\bx = \int_{\mathbb{R}^{2d}} \bx^{\otimes 2q} K(\bx-\by) L(\by) \, \diff\bx \diff\by \\
		&= \int_{\mathbb{R}^{2d}} (\by+\bz)^{\otimes 2q}K(\bz)L(\by) \, \diff\by\diff\bz = \S_{d,2q}\sum_{p=0}^{2q} \binom{2q}{p}  \bmu_p (L) \otimes  \bmu_{2q-p} (K).
	\end{align*}
	The final expression follows by noting that, by symmetry, all the odd-order moments are null.
\end{proof}

\begin{proof}[Proof of Theorem~\ref{thm:twicing}]
	Applying Lemma \ref{lem:twicing} with $K=K_2$ and $L=K_{k-2}$ yields $ \bmu_{2j}(K_2*K_{k-2})=\S_{d,2j} \bmu_{2j}(K_2)= \bmu_{2j}(K_2)$ for $j=0,1,\dots,r-2$ and that $ \bmu_{k-2}(K_2*K_{k-2})=\S_{d,k-2}\{ \bmu_{k-2}(K_2)+ \bmu_{k-2}(K_{k-2})\}= \bmu_{k-2}(K_2)+ \bmu_{k-2}(K_{k-2})$,
	and we also have $ \bmu_j(K_2*K_{k-2})={\bm 0}$ for all odd $j$, by symmetry. This shows that $ \bmu_{k-2}(K_k)={\bm 0}$, so that $K_k$ is a kernel of order $k$.

	If we denote by $\delta_0$ the Dirac delta distribution (i.e., the neutral element of the convolution product), by iterating the recurrence relation, it is possible to formally write
	$K_k=\sum_{j=0}^{r-1}(\delta_0-K_2)^{*j}*K_2$
	if we understand that $(\delta_0-K_2)^{*0}=\delta_0$. Then, using the binomial expansion for the convolution power, the change of index $\ell=j-i$, and swapping the summation order, we arrive at
	\begin{align*}
		K_k&=\sum_{j=0}^{r-1}\sum_{i=0}^j(-1)^{j-i}\binom{j}{i}K_2^{*j-i+1}=\sum_{j=0}^{r-1}\sum_{\ell=0}^j(-1)^{\ell}\binom{j}{\ell}K_2^{*\ell+1}\\&=\sum_{\ell=0}^{r-1}(-1)^{\ell}K_2^{*\ell+1}\sum_{j=\ell}^{r-1}\binom{j}{\ell}=\sum_{\ell=0}^{r-1}(-1)^{\ell}\binom{r}{\ell+1}K_2^{*\ell+1},
	\end{align*}
where, in the last step, we used the hockey-stick identity to write $\sum_{j=\ell}^{r-1}\binom{j}{\ell}=\binom{r}{\ell+1}$.

Finally, if we denote ${\bm v}_j= \bmu_j(K_j)\in\mathbb R^{d^j}$ for $j=2,4,\dots,k$, by Lemma \ref{lem:twicing} it follows that
\begin{align*}
{\bm v}_k&=-\frac{k!}{(k-2)!2}\S_{d,k}({\bm v}_{k-2}\otimes{\bm v}_2)=\frac{k!}{(k-4)!2^2}\S_{d,k}(\S_{d,k-2}\otimes\bI_{d^2})({\bm v}_{k-4}\otimes{\bm v}_2^{\otimes2})\\
&=\cdots=(-1)^{r-1}\frac{k!}{2!2^{r-1}}{\bm\Gamma}_{d,k}{\bm v}_2^{\otimes r},
\end{align*}
where ${\bm\Gamma}_{d,k}=\prod_{j=0}^{r-1}(\S_{d,k-2j}\otimes\bI_{d^{2j}})=\S_{d,k}\cdot(\S_{d,k-2}\otimes\bI_{d^2})\cdots(\S_{d,2}\otimes\bI_{d^{k-2}})$. To complete the proof, note that for every permutation matrix ${\bf P}_\sigma$ of the $k$ Kronecker factors we have $\S_{d,k}{\bf P}_\sigma=\S_{d,k}$. Since $\S_{d,k-2j}\otimes\bI_{d^{2j}}$ is an average of such permutation matrices, it follows that also $\S_{d,k}(\S_{d,k-2j}\otimes\bI_{d^{2j}})=\S_{d,k}$ for each $j$, and hence ${\bm\Gamma}_{d,k}=\S_{d,k}$.
\end{proof}

\subsection{Proof of Theorem~\ref{thm:beta}}

The calculation of the $k$th moment of the beta-based kernel relies on Lemma~\ref{lem:monomial} which shows formulas for the integral of a mixed monomial over the unit ball $\mathbb{B}_d$.

\begin{lemma} \label{lem:monomial}
The integrals of the monomials of $\bx$ over the unit ball $\mathbb{B}_d$ are
\begin{align*}
\int_{\mathbb{B}_d} \bx^{\otimes 2r} \, \diff \bx
&= \frac{\pi^{d/2}}{2^{r} \Gamma(d/2+r+1)}  \bmu_{2r}(\phi) \\
\int_{\mathbb{B}_d} \bx^{\otimes 2r} (\bx^\top \bx)^\ell \, \diff \bx
&= \frac{\pi^{d/2}}{2^{r+\ell} \Gamma(d/2+r+\ell+1)} [\bI_{d^{2r}} \otimes (\vec^\top \bI_d)^{\otimes \ell}]  \bmu_{2r+2\ell}(\phi) \\
&=\frac{1}{d+2r+2\ell}\omega_{d-1}\bmoment_{d,2r}
\end{align*}
where $\bmu_{2r}(\phi) = \OF(2r) \S_{d,2r} (\vec \bI_d)^{\otimes r}$ and $\bmoment_{d,2r}=\vartheta_{d,2r}\,\S_{d,2r}(\vec\bI_d)^{\otimes r}.$
\end{lemma}

\begin{proof}[Proof of Lemma~\ref{lem:monomial}]
Adapting the proofs of \citet{Fol01} and \citet[Theorem~1]{Du15}, we have
\begin{align*}
\int_{\mathbb{B}_d}  \bx^{\otimes 2r} \, \diff \bx
&= \frac{2}{(d+2r) \Gamma((d+2r)/2)}
\int_{\mathbb{R}^d} \bx^{\otimes 2r} \exp(-\bx^\top \bx) \, \diff\bx \\
&= \frac{\pi^{d/2}}{(d+2r) 2^{r-1} \Gamma((d+2r)/2)}\int_{\mathbb{R}^d} \bx^{\otimes 2r} \phi(\bx) \, \diff\bx.
\end{align*}
Substituting
$ \bmu_{2r} (\phi) = \int_{\mathbb{R}^d} \bx^{\otimes 2r} \phi(\bx) \, \diff\bx = \OF(2r) \S_{d,2r} (\vec \bI_d)^{\otimes r}$ from \citet{Hol88} completes the first result. Analogously we have
 \begin{align*}
\int_{\mathbb{B}_d}  \bx^{\otimes 2r} (\bx^\top\bx)^\ell \, \diff \bx
&= \frac{\pi^{d/2}}{(d+2r+2\ell) 2^{r+\ell-1} \Gamma((d+2r+2\ell)/2)} \int_{\mathbb{R}^d} \bx^{\otimes 2r}(\bx^\top\bx)^\ell \phi(\bx) \, \diff\bx \\
&= \frac{\pi^{d/2}}{2^{r+\ell} \Gamma(d/2+r+\ell+1)} \int_{\mathbb{R}^d}  \bx^{\otimes 2r}(\bx^\top\bx)^\ell \phi(\bx) \, \diff\bx,
\end{align*}
and $\bx^{\otimes 2r}(\bx^\top\bx)^\ell = [\bI_{d^{2r}} \otimes (\vec^\top \bI_d)^{\otimes \ell}] \bx^{\otimes 2r + 2\ell}$, which completes the second result.

As in the proof of Theorem \ref{thm:scalar}, for $\bx\in\mathbb B_d$ use the change of variables $\bx=t\bxi$, where $\bxi\in\mathbb S^{d-1}$ and $t=\|\bx\|\in[0,1]$, with $\diff\bx=t^{d-1}\,\diff t\,\diff\bxi$. Then,
\begin{align*}
\int_{\mathbb{B}_d}  \bx^{\otimes 2r} (\bx^\top\bx)^\ell \, \diff \bx
&=\int_0^1\int_{\mathbb S^{d-1}}  t^{2r}\bxi^{\otimes 2r} t^{2\ell}t^{d-1}\,\diff t\,\diff\bxi\\
&=\left[\int_0^1 t^{2r+2\ell+d-1}\,\diff t\right]\left[\int_{\mathbb S^{d-1}} \bxi^{\otimes 2r}\, \diff\bxi\right]=\frac{1}{d+2r+2\ell}\omega_{d-1}\bmoment_{d,2r}. \qedhere
\end{align*}
\end{proof}

\begin{proof}[Proof of Theorem~\ref{thm:beta}]
We begin with the identity
\begin{align*}
\bx^\top \D \{ (1-\bx^\top \bx)^p \}
&= \bx^\top  \sum_{j=0}^p (-1)^j \binom{p}{j} \D \{ (\bx^\top\bx)^j \} = \bx^\top \sum_{j=0}^p (-1)^j \binom{p}{j} 2j(\bx^\top\bx)^{j-1}  \bx \\
&= \sum_{j=0}^p (-1)^j \binom{p}{j} 2j (\bx^\top\bx)^j
\end{align*}
which is the same as the binomial expansion of $(1-\bx^\top \bx)^p$ except for the additional $2j$ factor in the summand. If we iterate the recursion in Theorem~\ref{thm:iter-deriv}, then we arrive at the expression for the $k$th order $p$th beta family kernel as
\begin{align*}
K_{k}(\bx;p)
&= \frac{c_p}{2^{r-1} (r-1)!}\bigg\{ \sum_{j=0}^p (-1)^j \binom{p}{j}  \bigg[ \prod_{\ell=2}^{r} (2j+2\ell+d-2)\bigg] (\bx^\top \bx)^j \bigg\} \indi{\bx^\top \bx \leq 1}.
\end{align*}
This is close to the theorem statement, except for the product sequence in the summand. To simplify this product, we first shift the index to start from zero and apply the result of \citet[Proposition~6.2]{DP07} or \citet[Equation~(18.8)]{JKB94} to express it as a ratio of gamma functions:
$$
\prod_{\ell=0}^{r-2} (d+2j+2+2\ell) = 2^{r-1} \frac{\Gamma((d+2j+2r)/2)}{\Gamma((d+2j+2)/2)}.
$$
Thus we arrive at the expression of the $k$th order kernel as in the theorem statement.

Take the theorem statement to be the induction hypothesis. It holds for $r=1$ since $K_2(\bx) = c_p \sum_{j=0}^p (-1)^j \binom{p}{j}(\bx^\top\bx)^j \, \indi{\bx^\top \bx \leq 1} = c_p (1-\bx^\top\bx)^p \, \indi{\bx^\top \bx \leq 1}$ holds. Suppose that it holds for a $k$th order $p$th beta family kernel. We have
\begin{align*}
\bx^\top \D K_{k}(\bx)
&= \frac{c_p}{(r-1)!} \sum_{j=1}^p (-1)^j \binom{p}{j} \frac{\Gamma(d/2+j+r)}{\Gamma(d/2+j+1)}
2j (\bx^\top \bx)^j \indi{\bx^\top \bx \leq 1}.
\end{align*}
Applying Theorem~\ref{thm:iter-deriv}, substituting the above expression for $\bx^\top \D K_{k}(\bx)$, noting that changing the summation in $\bx^\top \D K_{k}(\bx)$ to start at $j=0$ does not affect its value, we obtain the $(k+2)$th order kernel as
\begin{align*}
K_{k+2} (\bx)
&= \frac{1}{2r} [(2r+d) K_{k}(\bx) + \bx^\top \D K_{k}(\bx)]  \\
&= \frac{1}{2r} \frac{c_p}{(r-1)!} \bigg\{ \sum_{j=0}^p (-1)^j \binom{p}{j} (d+2j+2r) \frac{\Gamma(d/2+j+r)}{\Gamma(d/2+j+1)}
(\bx^\top \bx)^j \bigg\} \indi{\bx^\top \bx \leq 1} \\
&= \frac{c_p}{r!}\bigg\{ \sum_{j=0}^p (-1)^j \binom{p}{j} \frac{\Gamma(d/2+j+r+1)}{\Gamma(d/2+j+1)}
(\bx^\top \bx)^j \bigg\}\indi{\bx^\top \bx \leq 1}
\end{align*}
which establishes the induction.

From Theorem~\ref{thm:iter-deriv}, the $k$th moment is $ \bmu_{k} (K_{k}(\cdot;p)) = (-1)^{r+1}  \bmu_{k}(K_2(\cdot;p))$. Applying Lemma~\ref{lem:monomial}, we have
\begin{align*}
 \bmu_{k}(K_2(\cdot;p))
&= c_p \int_{\mathbb B_d} \bx^{\otimes 2r} (1-\bx^\top \bx)^p \, \diff \bx
 = c_p  \sum_{j=0}^p (-1)^j \binom{p}{j} \int_{\mathbb B_d} \bx^{\otimes 2r} (\bx^\top\bx)^j \, \diff \bx \\
&= c_p \sum_{j=0}^p (-1)^j \binom{p}{j} \frac{\pi^{d/2} \OF(2r+2j)}{2^{r+j}\Gamma(d/2+r+j+1)} [\bI_{d^{2r}} \otimes (\vec^\top \bI_d)^{\otimes j}] \S_{d,2r+2j} (\vec \bI_d)^{\otimes r+j}
\end{align*}
since $\bmu_{2r+2j}(\phi) = \OF(2r+2j) \S_{d,2r+2j} (\vec \bI_d)^{\otimes r+j}$.
To verify that this is not identically zero, we compute the scalar moment
\begin{align*}
m_{k}(K_2(\cdot;p))
&= c_p \sum_{j=0}^p (-1)^j \binom{p}{j} \int_{\mathbb B_d} (\bx^\top\bx)^{r+j} \, \diff \bx \\
&= c_p \sum_{j=0}^p (-1)^j \binom{p}{j} \frac{dv_d}{d+2r+2j} = \prod_{j=0}^p \Big(\frac{d+2j}{d+2r+2j}\Big)
\end{align*}
where the last two equalities  follow from Theorems~1(ii) and 1(i) respectively from \citet{Du15}.
Since $m_{k}(K_2(\cdot;p)) > 0$, then $m_{k}(K_k(\cdot;p)) =(-1)^{r+1}m_{k}(K_2(\cdot;p))\neq 0$ and hence the vector moment $\bmu_{k} (K_{k}(\cdot;p))$ is not identically zero.
\end{proof}

\subsection{Proof of Theorem \ref{thm:gaussian}}

\begin{proof}[Proof of Theorem~\ref{thm:gaussian}]
Regarding the polynomial form, the goal is to show that the Gaussian-based kernel of order $k=2r$ is $G_{k}(\bx)=\{(r-1)!2^{r-1}\}^{-1}\sum_{j=0}^{r-1}a_{j}(\bx^\top\bx)^{j}\phi(\bx)$, where
$$a_{j}=(-1)^j\binom{r-1}{j}\frac{(d+2r-2)!!}{(d+2j)!!},\quad\text{ for }j=0,1,\dots,r-1.$$
We prove it by induction on $r$. The result holds for $r=1$, since then we have $a_0=1$. So suppose that the result holds for the Gaussian-based kernels of order up to $2r-2$ and we show that it holds for $k=2r$. By the induction hypothesis we know that
$$G_{2r-2}(\bx)=\frac{1}{(r-2)!2^{r-2}}\sum_{j=0}^{r-2}(-1)^j\binom{r-2}{j}\frac{(d+2r-4)!!}{(d+2j)!!}(\bx^\top\bx)^j\phi(\bx)$$
and, in addition, by the recurrence formula in Theorem \ref{thm:iter-deriv} we can express $G_{2r}$ in terms of $G_{2r-2}$ as
\begin{align*}
	G_{2r} (\bx) = \frac{1}{2r-2} \{(d+2r-2) G_{2r-2}(\bx) + \bx^\top \D G_{2r-2}(\bx)\}.
\end{align*}
Now, for $j\geq0$ we have $\bx^\top\D\{(\bx^\top\bx)^j\phi(\bx)\}=\{2j(\bx^\top\bx)^{j}-(\bx^\top\bx)^{j+1}\}\phi(\bx)$. Therefore,
\begin{align*}
	G_{2r} (\bx) &= \frac{1}{(r-1)!2^{r-1}}\sum_{j=0}^{r-2}(-1)^j\binom{r-2}{j}\frac{(d+2r-4)!!}{(d+2j)!!}(d+2r-2+2j)(\bx^\top\bx)^j\phi(\bx)\\
    &\quad-\frac{1}{(r-1)!2^{r-1}}\sum_{j=0}^{r-2}(-1)^j\binom{r-2}{j}\frac{(d+2r-4)!!}{(d+2j)!!}(\bx^\top\bx)^{j+1}\phi(\bx).
\end{align*}
Apart from the (correct) front factor $\{(r-1)!2^{r-1}\}^{-1}$, the coefficient of $(\bx^\top\bx)^0$ is
$$\frac{(d+2r-4)!!}{d!!}(d+2r-2)=\frac{(d+2r-2)!!}{d!!}=a_{0}.$$
Similarly, omitting the front factor, the coefficient of $(\bx^\top\bx)^{r-1}$ is
$$-(-1)^{r-2}\frac{(d+2r-4)!!}{(d+2r-4)!!}=(-1)^{r-1}=a_{r-1}.$$
For $j=1,2,\dots,r-2$, again without the front factor, the coefficient of $(\bx^\top\bx)^j$ is
\begin{align*}
	&(-1)^j\binom{r-2}{j}\frac{(d+2r-4)!!}{(d+2j)!!}(d+2r-2+2j)-(-1)^{j-1}\binom{r-2}{j-1}\frac{(d+2r-4)!!}{(d+2j-2)!!}\\
		&\quad=(-1)^j\frac{(d+2r-4)!!}{(d+2j)!!}\bigg\{\binom{r-2}{j}(d+2r-2+2j)+\binom{r-2}{j-1}(d+2j)\bigg\}\\
        &\quad=(-1)^j\frac{(d+2r-4)!!}{(d+2j)!!}(d+2r-2)\binom{r-1}{j}=a_{j}.
\end{align*}
In the last line we used the fact that, from the equality $2j\binom{r-2}{j}=2(r-1-j)\binom{r-2}{j-1}$ and Pascal's identity $\binom{r-2}{j}+\binom{r-2}{j-1}=\binom{r-1}{j}$, we have
\begin{align*}
    \binom{r-2}{j}&(d+2r-2+2j)+\binom{r-2}{j-1}(d+2j)\\&=\binom{r-2}{j}(d+2r-2)+(2r-2-2j)\binom{r-2}{j-1}+\binom{r-2}{j-1}(d+2j)\\
    &=\binom{r-2}{j}(d+2r-2)+\binom{r-2}{j-1}(d+2r-2) =\binom{r-1}{j}(d+2r-2),
\end{align*}
thus completing the proof for the polynomial form.

Then, Theorem \ref{thm:iter-deriv} gives $\bmu_k(G_k)=(-1)^{r+1}\bmu_k(\phi)=(-1)^{r+1}(2r-1)!!\S_{d,2r}(\vec\bI_d)^{\otimes r}$ \citep{Hol88}; in particular, $\bmu_{2r-2}(G_{2r-2}) = (-1)^r(2r-3)!!\S_{d,2r-2}(\vec\bI_d)^{\otimes r-1}$. Since $(2r-3)!! = (2r-2)!/\{(r-1)!2^{r-1}\}$  and $\S_{d,2r-2}\D^{\otimes 2r-2}= \D^{\otimes 2r-2}$, the recurrence relation in Theorem \ref{thm:deriv}, applied to $K_2=\phi$ and $K_{2r-2}=G_{2r-2}$, gives
$$G_{2r}(\bx)=G_{2r-2}(\bx)+\frac{(-1)^{r-1}}{(r-1)!2^{r-1}}(\vec^\top\bI_d)^{\otimes r-1}\D^{\otimes 2r-2}\phi(\bx).$$
Therefore, the second, derivative-based formula for $G_{2r}(\bx)$ follows from induction on $r$.
\end{proof}

\subsection{Proof of Theorem~\ref{thm:normal}}

Before we proceed to the proof, we assert an auxiliary Lemma~\ref{lem:moments}, of independent interest and useful for the following developments, which presents the relationship between different vectorized moments of standard normal random vectors.

Recall that for a symmetric $d\times d$ matrix $\mat A$ and a nonnegative integer $r$ we define $\nu_{r}(\mat A)=\mathbb E\{(\bZ^\top\mat A\bZ)^r\}$, where $\bZ$ denotes a random vector with a $d$-variate standard Gaussian distribution.
Efficient recursive formulas to compute these moments are given in \citet{Hol96b} and \citet[Section 6.2]{CD15}, and concise formulas exist for particular cases; e.g., for $\bA=\bI_d$ we have
$\nu_r(\bI_d)=\mathbb E\{(\bZ^\top\bZ)^r\}=\prod_{j=1}^r(d+2j-2)=2^r \Gamma(r+d/2)/\Gamma(d/2)
$,
as shown in \citet[][Section 18.3]{JKB94}.

\begin{lemma}\label{lem:moments}
	Let $\bZ$ be a $d$-variate random vector with $N({\mathbf 0},\bI_d)$ distribution and, for nonnegative integers $p,q$, consider the vectors $\bv_1=\mathbb E(\bZ^{\otimes 2q})$ and $\bm v_2=\mathbb E\{(\bZ^\top\bZ)^p\bZ^{\otimes 2q}\}$, both in $\mathbb R^{d^{2q}}$.
	\begin{enumerate}[label=(\roman*)]
	\item The vectors $\bv_1$ and $\bv_2$ are proportional, i.e. $\bv_2=a_{d,p,q}\bv_1$ with
	$$a_{d,p,q}=\prod_{m=0}^{p-1}(2q+d+2m)=2^p\frac{\Gamma(p+q+d/2)}{\Gamma(q+d/2)}\in\mathbb R.$$
	\item It follows that
	$\{(\vec^\top\bI_d)^{\otimes p}\otimes\bI_{d^{2q}}\}\S_{d,2p+2q}(\vec\bI_d)^{\otimes p+q}=\tilde a_{d,p,q}\S_{d,2q}(\vec\bI_d)^{\otimes q}$
    where $\tilde a_{d,p,q}=a_{d,p,q}/a_{1,p,q}=a_{d,p,q}{\rm OF}(2q)/{\rm OF}(2p+2q) \in\mathbb R$.
	For $q=0$ this yields
	$$(\vec^\top\bI_d)^{\otimes p}\S_{d,2p}(\vec\bI_d)^{\otimes p}=\prod_{m=0}^{p-1}(d+2m)/(1+2m)=1/\vartheta_{d,2p}.$$
	\item Moreover, $\nu_{r,s}(\bI_d,\mat B)=a_{d,r,s}\nu_{s}(\mat B)$ for any matrix $\mat B\in\mathcal M_{d\times d}$.
	\end{enumerate}
\end{lemma}

\begin{proof}[Proof of Lemma~\ref{lem:moments}]
	{\it (i)} We proceed by induction on $p$. The formula is trivial for $p=0$ (either understanding $\prod_{m=0}^{-1}=1$, or using the second expression for the proportionality constant). The case $p=1$ is already proved in Section 5.9.2 in \cite{CD18}; here we offer an alternative, simpler proof: note that the nonnull coordinates of $\bv_1$ take the form $\mathbb E(Z_1^{2q_1}\cdots Z_d^{2q_d})$ for some nonnegative integers $q_1,\dots,q_d$ such that $\sum_{i=1}^d q_i=q$, where $\bZ=(Z_1,\dots,Z_d)$. The corresponding coordinate in $\bv_2$ is $\sum_{i=1}^d\mathbb E(Z_i^2Z_1^{2q_1}\cdots Z_d^{2q_d})$, but take into account that $Z_1^2,\dots,Z_d^2$ are independent random variables with $\chi_1^2$ distribution, so that $\mathbb E(Z_i^{2q_i+2})=\mathbb E\{(Z_i^2)^{q_i+1}\}=\prod_{j=1}^{q_i+1}(2j-1)=(2q_i+1)\prod_{j=1}^{q_i}(2j-1)=(2q_i+1)\mathbb E(Z_i^{2q_i})$ \citep[see][Section 18.3]{JKB94}. This implies, using independence, that  $\sum_{i=1}^d\mathbb E(Z_i^2Z_1^{2q_1}\cdots Z_d^{2q_d})= \sum_{i=1}^d(2q_i+1)\mathbb E(Z_1^{2q_1}\cdots Z_d^{2q_d})=(2q+d)\mathbb E(Z_1^{2q_1}\cdots Z_d^{2q_d})$, thus showing the formula for $p=1$ and any $q$.

	For the induction step, suppose that the formula holds for $p-1$ and any nonnegative integer $q$, and we show that it holds for $p$. As before, for a nonnull coordinate $\mathbb E(Z_1^{2q_1}\cdots Z_d^{2q_d})$ of $\bv_1$ with $\sum_{i=1}^dq_i=q$, apply the induction hypothesis to the corresponding coordinate of $\bv_2$ to obtain
	\begin{align*}
		\mathbb E\{(\bZ^\top\bZ)^pZ_1^{2q_1}\cdots Z_d^{2q_d}\}&=\sum_{i=1}^d\mathbb E\{Z_i^2(\bZ^\top\bZ)^{p-1}Z_1^{2q_1}\cdots Z_d^{2q_d}\}\\
		&=\sum_{i=1}^d\mathbb E\{(\bZ^\top\bZ)^{p-1}Z_1^{2q_1}\cdots Z_i^{2(q_i+1)}\cdots Z_d^{2q_d}\}\\
		&=\sum_{i=1}^da_{d,p-1,q+1}\mathbb E\{Z_1^{2q_1}\cdots Z_i^{2(q_i+1)}\cdots Z_d^{2q_d}\}\\
		&=a_{d,p-1,q+1}\sum_{i=1}^d(2q_i+1)\mathbb E(Z_1^{2q_1}\cdots Z_i^{2q_i}\cdots Z_d^{2q_d})\\
		&=a_{d,p-1,q+1}(2q+d)\mathbb E(Z_1^{2q_1}\cdots Z_d^{2q_d}),
	\end{align*}
	where the fourth line is derived as in the case $p=1$ above. The proof is completed by noting that $a_{d,p-1,q+1}(2q+d)=a_{d,p,q}$.

	{\it (ii)}  To prove the relationship between the two vectors involving the symmetrizer matrices note that, with the notation in this lemma, we can write $\bv_1=a_{1,q,0}\S_{d,2q}(\vec\bI_d)^{\otimes q}$ \citep{Hol88} and, similarly,
	$$\bv_2=\{(\vec^\top\bI_d)^{\otimes p}\otimes\bI_{d^{2q}}\}\mathbb E(\bZ^{\otimes 2p+2q})=a_{1,p+q,0}\{(\vec^\top\bI_d)^{\otimes p}\otimes\bI_{d^{2q}}\}\S_{d,2p+2q}(\vec\bI_d)^{\otimes p+q}.$$
	This implies that $\tilde a_{d,p,q}=a_{d,p,q}a_{1,q,0}/a_{1,p+q,0}$ and, to conclude, it suffices to note that $a_{1,p+q,0}/a_{1,q,0}=a_{1,p,q}={\rm OF}(2p+2q)/{\rm OF}(2q)$.

	{\it (iii)} Finally, note that
	\begin{align*}
		\nu_{r,s}(\bI_d,\mat B)&=\mathbb E\{(\bZ^\top\bZ)^r(\bZ^\top\mat B\bZ)^s\}=(\vec^\top\mat B)^{\otimes s}\mathbb E\big\{(\bZ^\top\bZ)^r\bZ^{\otimes 2s}\big\}\\&=a_{d,r,s}(\vec^\top\mat B)^{\otimes s}\mathbb E(\bZ^{\otimes 2s})=a_{d,r,s}\mathbb E\{(\bZ^\top\mat B\bZ)^{s}\}=a_{d,r,s}\nu_s(\mat B).\qedhere
	\end{align*}
\end{proof}

We will use Lemma \ref{lem:moments} to simplify some of the quantities appearing in the error formula for the Gaussian case in Theorem~\ref{thm:normal}. Note also that
\begin{equation}\label{eq:D2p_phi0}
    \D^{\otimes 2p}\phi_\bSigma({\bf0})=(-1)^p(2\pi)^{-d/2}{\rm OF}(2p)|\bSigma|^{-1/2}\S_{d,2p}(\vec\bSigma^{-1})^{\otimes p},
\end{equation}
which can be deduced from Equation (3.6) in \cite{Hol96a}.

\begin{proof}[Proof of Theorem~\ref{thm:normal}]
Recall the general AMISE formula given in \eqref{eq:AMISE},
\begin{align*}
\AMISE &\{ \D^{\otimes s} \hat{f} (\cdot; \bH) \} = n^{-1} |\bH|^{-1/2} \tr \{ (\bH^{-1})^{\otimes s} {\bf R} (\D^{\otimes s} K)\} \nonumber\\
&+ \frac{1}{(k!)^2} \tr \big( [ \bI_{d^s} \otimes  \{\bmu_{k}(K)^\top(\bH^{1/2})^{\otimes k}\} ] {\bf R} (\D^{\otimes s+k} f) [\bI_{d^s} \otimes \{(\bH^{1/2})^{\otimes k}  \bmu_{k}(K)\} ]  \big).
\end{align*}
To obtain the formulas for the Gaussian-based kernels and the Gaussian density we need to find the corresponding quantities and plug them in the previous expression.

For the bias, when $f=\phi_\bSigma$ Equation (5.35) in \cite{CD18} shows that
$$\mat R(\D^{\otimes s+k}f)=2^{-(d+s+k)}\pi^{-d/2}|\bSigma|^{-1/2}(\bSigma^{-1/2})^{\otimes s+k}\mathbb E\big\{(\bZ\bZ^\top)^{\otimes s+k}\big\}(\bSigma^{-1/2})^{\otimes s+k},$$
where $\bZ$ denotes a random vector with standard $d$-variate normal distribution. On the other hand, when $K$ is either of the two Gaussian-based kernels of order $k=2r$ we have $\bmu_{k}(K)=(-1)^{r+1}(2r)!2^{-r}D_r^{1/2}\S_{d,2r}(\vec\bI_d)^{\otimes r}$, so it follows that $(\bH^{1/2})^{\otimes k}\bmu_{k}(K)=(-1)^{r+1}(2r)!2^{-r}D_r^{1/2}\S_{d,2r}(\vec\bH)^{\otimes r}$. This means that the asymptotic integrated squared bias can be written as $D_r2^{-(d+s+4r)}\pi^{-d/2}|\bSigma|^{-1/2}\mathbb E\tr(\bv\bv^\top)$,
where
\begin{align*}
\bv&=[\bI_{d^s}\otimes\{(\vec^\top\bH)^{\otimes r}\S_{d,2r}\}](\bSigma^{-1/2})^{\otimes s+2r}\bZ^{\otimes s+2r}\\
&=(\bSigma^{-1/2}\bZ)^{\otimes s}(\vec^\top\bH)^{\otimes r}\S_{d,2r}(\bSigma^{-1/2})^{\otimes 2r}\bZ^{\otimes 2r}\\
&=(\bSigma^{-1/2}\bZ)^{\otimes s}[\{\vec^\top(\bSigma^{-1/2}\bH\bSigma^{-1/2})\}\bZ^{\otimes 2}]^r\\
&=(\bSigma^{-1/2}\bZ)^{\otimes s} (\bZ^\top\bSigma^{-1/2}\bH\bSigma^{-1/2}\bZ)^r.
\end{align*}
Hence, the asymptotic integrated squared bias finally reads
$D_r2^{-(d+s+4r)}\pi^{-d/2}|\bSigma|^{-1/2} \cdot \nu_{s,2r}(\bSigma^{-1},\bSigma^{-1/2}\bH\bSigma^{-1/2})$,
as announced.

Regarding the asymptotic integrated variance notice that, reasoning as in  \citet[][p. 830]{CDW11}, $\tr \{ (\bH^{-1})^{\otimes s} {\bf R} (\D^{\otimes s} K)\}=(\vec^\top\bH^{-1})^{\otimes s}\vec {\bf R} (\D^{\otimes s} K)$. Therefore, we need to find explicit expressions for $\vec {\bf R} (\D^{\otimes s} K)$ for both types of Gaussian-based kernels. We proceed separately for each of them. For the Gaussian-based kernel $K=G_{2r}$, since $\D^{\otimes 2s}\{(\vec^\top\bI_d)^{\otimes j}\D^{\otimes 2j}\phi(\bx)\}=\{(\vec^\top\bI_d)^{\otimes j}\otimes \bI_{d^{2s}}\}\D^{\otimes 2j+2s}\phi(\bx)$, we can write
	\begin{align*}
		\vec{\bf R}(&\D^{\otimes s}G_{2r})\\
		&=\int_{\mathbb R^d}\D^{\otimes s}G_{2r}(\bx)\otimes \D^{\otimes s}G_{2r}(\bx)\diff\bx =(-1)^s\int_{\mathbb R^d}\D^{\otimes 2s}G_{2r}(\bx)G_{2r}(\bx)\diff\bx\\
		&=\sum_{j,j'=0}^{r-1}\frac{(-1)^{j+j'+s}}{j!j'!2^{j+j'}}\int_{\mathbb R^d}\D^{\otimes 2s}\{(\vec^\top\bI_d)^{\otimes j}\D^{\otimes 2j}\phi(\bx)\}\{(\vec^\top\bI_d)^{\otimes j'}\D^{\otimes 2j'}\phi(\bx)\}\diff\bx\\
		&=\sum_{j,j'=0}^{r-1}\frac{(-1)^{j+j'+s}}{j!j'!2^{j+j'}}\{(\vec^\top\bI_d)^{\otimes j+j'}\otimes \bI_{d^{2s}}\}\int_{\mathbb R^d}\D^{\otimes 2j'}\phi(\bx)\otimes \D^{\otimes 2j+2s}\phi(\bx)\diff\bx\\
		&=\sum_{j,j'=0}^{r-1}\frac{(-1)^{j+j'+s}}{j!j'!2^{j+j'}}\{(\vec^\top\bI_d)^{\otimes j+j'}\otimes \bI_{d^{2s}}\}\D^{\otimes 2j+2j'+2s}\phi_{2\bI_d}(\mathbf 0)\\
		&=(4\pi)^{-d/2}\sum_{j,j'=0}^{r-1}\frac{(2j+2j'+2s)!}{j!j'!(j+j'+s)!2^{3j+3j'+2s}}\{(\vec^\top\bI_d)^{\otimes j+j'}\otimes \bI_{d^{2s}}\}\\
		&\quad\times \S_{d,2j+2j'+2s}(\vec\bI_d)^{\otimes j+j'+s}\\
		&=(4\pi)^{-d/2}\sum_{j,j'=0}^{r-1}\frac{(2j+2j'+2s)!}{j!j'!(j+j'+s)!2^{3j+3j'+2s}}\tilde a_{d,j+j',s}\S_{d,2s}(\vec\bI_d)^{\otimes s}\\
		&=2^{-(d+s)}\pi^{-d/2}C_{d,r,s} {\OF(2s) }\S_{d,2s}(\vec\bI_d)^{\otimes s}.
		\end{align*}
The fifth equality follows from Equation (5.32) in \cite{CD18}, the sixth one by applying \eqref{eq:D2p_phi0}, and the seventh one from Lemma \ref{lem:moments} above.

For the twicing Gaussian-based kernel $K=\widetilde G_{2r}$, proceeding similarly we have
\begin{align*}
\vec{\bf R}(\D^{\otimes s} \widetilde G_{2r})
&=(-1)^s\int_{\mathbb R^d}\D^{\otimes 2s} \widetilde G_{2r}(\bx) \widetilde G_{2r}(\bx)\diff\bx\\
&=\sum_{j,j'=1}^{r} (-1)^{j+j'+s} \binom{r}{j} \binom{r}{j'}\int_{\mathbb R^d}\{ \D^{\otimes 2s}\phi_{j\bI_d} (\bx) \} \{\phi_{j'\bI_d} (\bx) \}\diff\bx\\
&=\sum_{j,j'=1}^{r} (-1)^{j+j'+s} \binom{r}{j} \binom{r}{j'} \D^{\otimes 2s} \phi_{(j+j')\bI_d} ({\bm 0}) \\
&= (2\pi)^{-d/2} \sum_{j,j'=1}^{r} (-1)^{j+j'} \binom{r}{j} \binom{r}{j'} (j+j')^{-(s+d/2)} \OF(2s) \S_{d,2s}(\vec \bI_d)^{\otimes s} \\
&= 2^{-(d+s)}\pi^{-d/2} \OF (2s) C_{d,r,s} \S_{d,2s}(\vec \bI_d)^{\otimes s},
\end{align*}
so with the definition of $C_{d,r,s}$ we obtain the same formula for $\vec {\bf R}(\D^{\otimes s} K)$ for both types of Gaussian-based kernels.
Using that expression, the asymptotic integrated variance reads
\begin{align*}
	 n^{-1} |\bH|^{-1/2} (\vec^\top&\bH^{-1})^{\otimes s}\vec {\bf R} (\D^{\otimes s} K)\\&=2^{-(d+s)}\pi^{-d/2}n^{-1} |\bH|^{-1/2}C_{d,r,s} \OF(2s) (\vec^\top\bH^{-1})^{\otimes s}\S_{d,2s}(\vec\bI_d)^{\otimes s}\\
	 &=2^{-(d+s)}\pi^{-d/2} C_{d,r,s}n^{-1} |\bH|^{-1/2}\nu_s(\bH^{-1}),
\end{align*}
as desired.

Next, reasoning as in \cite{CDW11}, it follows that the bandwidth matrix minimizing ${\rm AMISE}(\bH)$ takes the form $\bH=\lambda\bSigma$ for some $\lambda>0$. For such a bandwidth we have
$\nu_s(\bH^{-1})=\nu_s(\lambda^{-1}\bSigma^{-1})=\lambda^{-s}\nu_s(\bSigma^{-1})$ and $\nu_{s,2r}(\bSigma^{-1},\bSigma^{-1/2}\bH\bSigma^{-1/2})=\nu_{s,2r}(\bSigma^{-1},\lambda\bI_d)=\lambda^{2r}\nu_{s,2r}(\bSigma^{-1},\bI_d)=\lambda^{2r}a_{d,2r,s}\nu_s(\bSigma^{-1})$, with the last equality due to Lemma \ref{lem:moments}. Therefore, for $K$ a Gaussian-based kernel of order $k=2r$ we have
$${\rm AMISE}(\lambda\bSigma)=2^{-(d+s)}\pi^{-d/2}|\bSigma|^{-1/2}\nu_s(\bSigma^{-1})\big(n^{-1}C_{d,r,s}\lambda^{-d/2-s}+D_r16^{-r}a_{d,2r,s}\lambda^{2r}\big).$$
The minimizer of $A\lambda^{-\alpha}+B\lambda^\beta$ is $\lambda_0=\{(\alpha A)/(\beta B)\}^{1/(\alpha+\beta)}$ and the achieved minimum is $(\alpha+\beta)\{(B/\alpha)^\alpha(A/\beta)^\beta\}^{1/(\alpha+\beta)}$ \citep[][Lemma 4a]{P62}, so ${\rm AMISE}(\bH)$ is minimized by taking
\begin{equation*}
\bH_{\rm AMISE}=\bigg\{\frac{(d+2s)16^rC_{d,r,s}}{4r\,a_{d,2r,s}D_r}\bigg\}^{2/(d+2s+4r)}\bSigma n^{-2/(d+2s+4r)},
\end{equation*}
which gives
\begin{align*}
\min_{\bH}{\rm AMISE}(\bH)
&=\frac{d+2s+4r}{2^{d+s+1}\pi^{d/2}}\bigg[\bigg\{\frac{2a_{d,2r,s}D_r}{(d+2s)16^r}\bigg\}^{s+d/2}\bigg(\frac{C_{d,r,s}}{2r}\bigg)^{2r}\bigg]^{2/(d+2s+4r)}\nonumber\\
&\quad\times|\bSigma|^{-1/2}\nu_s(\bSigma^{-1})n^{-4r/(d+2s+4r)}.\qedhere
\end{align*}
\end{proof}

\subsection{Proof of Theorem \ref{thm:exactMISE}}

\begin{proof}[Proof of Theorem \ref{thm:exactMISE}]
Start from Theorem 1 in \cite{CDW11}, which for an arbitrary kernel $K$ shows that
\begin{align*}
\mathrm{MISE} \lbrace {\D^{\otimes s}\hat f}(\cdot;\bH) \rbrace &=\tr\mat R(\D^{\otimes
s}f)+n^{-1}|\bH|^{-1/2}\tr\big((\bH^{-1})^{\otimes s}\mat
R(\D^{\otimes s}K)\big)\\&\quad+(1-n^{-1})\tr\mat R_{K*K,\bH,s}(f)
-2\tr\mat R_{K,\bH,s}(f).
\end{align*}
The second term is the same as in the AMISE expression provided in Theorem \ref{thm:normal}. The first term can be obtained by using
\begin{align*}
    \tr\mat R(\D^{\otimes s}f)&=(\vec^\top\bI_{d^s})\vec {\bf R} (\D^{\otimes s} f)\\
    &=(-1)^s\sum_{\ell,\ell'=1}^Lw_\ell w_{\ell'}(\vec^\top\bI_{d})^{\otimes s}\D^{\otimes 2s}\phi_{\bSigma_\ell+\bSigma_{\ell'}}(\bmu_\ell-\bmu_{\ell'}) =\mathcal U_s(\bH;0,0).
\end{align*}
Therefore, the only terms remaining are $\tr\mat R_{K*K,\bH,s}(f)$ and $\tr\mat R_{K,\bH,s}(f)$. The two of them are of similar nature, the first one involving the convolved kernel $K*K$ where the second one has simply $K$.

Let us consider the latter first. Recall that $G_{2r}(\bx)=\sum_{j=0}^{r-1}\frac{(-1)^j}{j!2^j}(\vec^\top\bI_d)^{\otimes j}\D^{\otimes 2j}\phi(\bx)$ and $f(\bx)=\sum_{\ell=1}^Lw_\ell\phi_{\bSigma_\ell}(\bx-\bmu_\ell)$. Then, using the convolution properties of normal density derivatives we obtain
\begin{align*}
    \tr\mat R_{K,\bH,s}(f)&=\tr\int_{\mathbb R^d}K_\bH*\D^{\otimes s}f(\bx)\D^{\otimes s}f(\bx)^\top\,\diff\bx\\
    &=\sum_{j=0}^{r-1}\sum_{\ell,\ell'=1}^L\frac{(-1)^j}{j!2^j}w_\ell w_{\ell'}\\
    &\quad\times \tr\int_{\mathbb R^d}\{(\vec^\top\bH)^{\otimes j}\D^{\otimes 2j}\phi_\bH\}*\D^{\otimes s}\phi_{\bSigma_\ell}(\bx-\bmu_\ell)\D^{\otimes s}\phi_{\bSigma_{\ell'}}(\bx-\bmu_{\ell'})^\top\,\diff\bx\\
    &=\sum_{j=0}^{r-1}\sum_{\ell,\ell'=1}^L\frac{(-1)^j}{j!2^j}w_\ell w_{\ell'}\\
    &\quad\times \tr\int_{\mathbb R^d}\{(\vec^\top\bH)^{\otimes j}\otimes\bI_{d^s}\}\D^{\otimes 2j+ s}\phi_{\bH+\bSigma_\ell}(\bx-\bmu_\ell)\D^{\otimes s}\phi_{\bSigma_{\ell'}}(\bx-\bmu_{\ell'})^\top\,\diff\bx\\
    &=\sum_{j=0}^{r-1}\sum_{\ell,\ell'=1}^L\frac{(-1)^j}{j!2^j}w_\ell w_{\ell'}\{(\vec^\top\bH)^{\otimes j}\otimes(\vec^\top\bI_{d})^{\otimes s}\}\\
    &\quad\times \int_{\mathbb R^d}\D^{\otimes 2j+ s}\phi_{\bH+\bSigma_\ell}(\bx-\bmu_\ell)\otimes \D^{\otimes s}\phi_{\bSigma_{\ell'}}(\bx-\bmu_{\ell'})\,\diff\bx\\
    &=(-1)^s\sum_{j=0}^{r-1}\sum_{\ell,\ell'=1}^L\frac{(-1)^j}{j!2^j}w_\ell w_{\ell'}\{(\vec^\top\bH)^{\otimes j}\otimes(\vec^\top\bI_{d})^{\otimes s}\}\\
    &\quad\times \D^{\otimes 2j+ 2s}\phi_{\bH+\bSigma_\ell+\bSigma_{\ell'}}(\bmu_\ell-\bmu_{\ell'}).
\end{align*}

To find an exact expression for the term $\tr\mat R_{K*K,\bH,s}(f)$, notice that for $K=G_{2r}$ we have $K_\bH*K_\bH(\bx)=\sum_{p,q=0}^{r-1}\frac{(-1)^{p+q}}{p!q!2^{p+q}}(\vec^\top\bH)^{\otimes p+q}\D^{\otimes 2p+2q}\phi_{2\bH}(\bx)$. Reasoning as before, this implies that
\begin{align*}
    \tr {\mat R}&_{K*K,\bH,s}(f)\\
    &=\tr\int_{\mathbb R^d}K_\bH*K_\bH*\D^{\otimes s}f(\bx)\D^{\otimes s}f(\bx)^\top\,\diff\bx\\
    &=\sum_{p,q=0}^{r-1}\sum_{\ell,\ell'=1}^L\frac{(-1)^{p+q}}{p!q!2^{p+q}}w_\ell w_{\ell'}\\
    &\quad\times \tr\int_{\mathbb R^d}\{(\vec^\top\bH)^{\otimes p+q}\D^{\otimes 2p+2q}\phi_{2\bH}\}*\D^{\otimes s}\phi_{\bSigma_\ell}(\bx-\bmu_\ell)\D^{\otimes s}\phi_{\bSigma_{\ell'}}(\bx-\bmu_{\ell'})^\top\,\diff\bx\\
    &=(-1)^s\sum_{p,q=0}^{r-1}\sum_{\ell,\ell'=1}^L\frac{(-1)^{p+q}}{p!q!2^{p+q}}w_\ell w_{\ell'}\{(\vec^\top\bH)^{\otimes p+q}\otimes(\vec^\top\bI_{d})^{\otimes s}\}\\
    &\quad\times \D^{\otimes 2p+2q+2s}\phi_{2\bH+\bSigma_\ell+\bSigma_{\ell'}}(\bmu_\ell-\bmu_{\ell'}).
\end{align*}
This completes the proof.
\end{proof}

\subsection{Exact MSE at the origin}

Note that the mean squared error ${\rm MSE}_{\bf 0}(\bH)=\mathbb E[\{\hat f({\bf 0};\bH)-f({\bf 0})\}^2]$ can be expressed as ${\rm MSE}_{\bf 0}(\bH)={\rm Var}\{\hat f({\bf 0};\bH)\}+[\mathbb E\{\hat f({\bf 0};\bH)\}-f({\bf 0})]^2$. Since $\mathbb E\{\hat f({\bf 0};\bH)\}=K_\bH*f({\bf 0})$ and ${\rm Var}\{\hat f({\bf 0};\bH)\}=n^{-1}\{K_\bH^2*f({\bf 0})-K_\bH*f({\bf 0})^2\}$ \citep[][p.~29]{CD18}, to compute ${\rm MSE}_{\bf0}(\bH)$ exactly it suffices to find expressions for $K_\bH*f({\bf 0})$ and $K_\bH^2*f({\bf 0})$. They are provided in the following result for the case where $f$ is the standard normal density and $K$ is a higher-order Gaussian-based kernel.

\begin{theorem}\label{thm:MSE0}
Let $f=\phi$ and $K=G_{k}$ with $k=2r$. Then
    \begin{align*}
        K_\bH*f({\bf 0})&=(2\pi)^{-d/2}|\bH+\bI_d|^{-1/2}\sum_{j=0}^{r-1}\frac{1}{j!2^j}\nu_j\big\{(\bH+\bI_d)^{-1}\bH\big\}\quad\text{and}\\
        K_\bH^2*f({\bf 0})&=(2\pi)^{-d}|\bH|^{-1/2}|\bH+2\bI_d|^{-1/2}\\
        &\quad\times\sum_{p,q=0}^{r-1}\frac{(-1)^{p+q}}{p!q!}\sum_{m=0}^{p+q}\frac{(-1)^mA_{m,p,q}}{2^{p+q-m}}\nu_m\big\{(\bH+2\bI_d)^{-1}\bH\big\},
    \end{align*}
    where
$$A_{m,p,q}=(-1/2)^{m+p+q}\sum_{k=0}^{\min\{m,p+q-m\}}4^ka_{1,k,0}\,a_{d,p+q-m-k,k}\,b_{2k,m-k, p,q},$$
with $a_{d,p,q}=\prod_{m=0}^{p-1}(d+2q+2m)$ and $b_{k,\ell, p,q}=\binom{p+q-k}{\ell}\sum_{j=0}^k(-1)^j\binom{p}{k-j}\binom{q}{j}$.
\end{theorem}

To show the second part of Theorem \ref{thm:MSE0} we need to obtain $(K_\bH)^2*f$ for $K=G_{2r}$ and $f=\phi$. But first, note that squaring $G_{2r}$ involves terms of the form $g(\bx)=(\vec^\top\bH)^{\otimes p+q}\big\{\D^{\otimes 2p}\phi_\bH(\bx)\otimes\D^{\otimes 2q}\phi_\bH(\bx)\big\}$. To find their convolution with $f$ we rely on the following lemma, which uses the same notation as in Theorem \ref{thm:MSE0}.

\begin{lemma}\label{lem:gf}
    The function $g(\bx)=(\vec^\top\bH)^{\otimes p+q}\big\{\D^{\otimes 2p}\phi_\bH(\bx)\otimes\D^{\otimes 2q}\phi_\bH(\bx)\big\}$ can be expanded as
    \begin{align*}
    g(\bx)&=(4\pi)^{-d/2}|\bH|^{-1/2}\sum_{m=0}^{p+q}A_{m,p,q}(\vec^\top\bH)^{\otimes m}\D^{\otimes 2m}\phi_{\bH/2}(\bx).
    \end{align*}
\end{lemma}

\begin{proof}[Proof of Lemma~\ref{lem:gf}]
Since the Fourier transform of $\D^{\otimes 2p}\phi_\bH$ is $\varphi_{\D^{\otimes 2p}\phi_\bH}(\bt)=(-i\bt)^{\otimes 2p}\varphi_{\phi_\bH}(\bt)$, it follows that the Fourier transform of $g$ is
\begin{align*}
    \varphi_g(\bt)&=\int_{\mathbb R^d}\exp(i\bt^\top\bx) g(\bx)\,\diff\bx\nonumber\\
    &=(2\pi)^{-d}(\vec^\top\bH)^{\otimes p+q}\int_{\mathbb R^d}\varphi_{\D^{\otimes 2p}\phi_\bH}(\bs)\otimes \varphi_{\D^{\otimes 2q}\phi_\bH}(\bt-\bs)\,\diff\bs\nonumber\\
    &=(2\pi)^{-d}(\vec^\top\bH)^{\otimes p+q}\int_{\mathbb R^d}\big\{(-i)^{2p}\bs^{\otimes 2p}\varphi_{\phi_\bH}(\bs)\big\}\otimes\big\{(-i)^{2q} (\bt-\bs)^{\otimes 2q}\varphi_{\phi_\bH}(\bt-\bs)\big\}\,\diff\bs\nonumber\\
     &=(-1)^{p+q}(2\pi)^{-d}(\vec^\top\bH)^{\otimes p+q}\int_{\mathbb R^d}\big\{\bs^{\otimes 2p}\otimes (\bt-\bs)^{\otimes 2q}\big\} \varphi_{\phi_\bH}(\bs)\varphi_{\phi_\bH}(\bt-\bs)\,\diff\bs.
\end{align*}
Noting that we can express $\varphi_{\phi_\bH}(\bs)=(2\pi)^{d/2}|\bH|^{-1/2}\phi_{\bH^{-1}}(\bs)$ and $\phi_{\bH^{-1}}(\bs)\phi_{\bH^{-1}}(\bs-\bt)=\phi_{2\bH^{-1}}(\bt)\phi_{(2\bH)^{-1}}(\bs-\bt/2)$ \citep[][Appendix C.2]{WJ95}, we can continue writing
\begin{align*}
    \varphi_g(\bt)&=(-1)^{p+q}|\bH|^{-1}(\vec^\top\bH)^{\otimes p+q}\int_{\mathbb R^d}\big\{\bs^{\otimes 2p}\otimes (\bt-\bs)^{\otimes 2q}\big\} \phi_{\bH^{-1}}(\bs)\phi_{\bH^{-1}}(\bt-\bs)\,\diff\bs\\
    &=(-1)^{p+q}|\bH|^{-1}\phi_{2\bH^{-1}}(\bt)(\vec^\top\bH)^{\otimes p+q}\int_{\mathbb R^d}\big\{\bs^{\otimes 2p}\otimes (\bt-\bs)^{\otimes 2q}\big\} \phi_{(2\bH)^{-1}}(\bs-\bt/2)\,\diff\bs.
\end{align*}
Next, use the change of variable $\bs-\bt/2=\bu$ in the previous integral, followed by $\bz=\{(2\bH)^{-1}\}^{-1/2}\bu$ (i.e., $\bu=(2\bH)^{-1/2}\bz$) to obtain
\begin{align*}
    \int_{\mathbb R^d}\big\{\bs^{\otimes 2p} \otimes &(\bt-\bs)^{\otimes 2q}\big\} \phi_{(2\bH)^{-1}}(\bs-\bt/2)\,\diff\bs\\&=\int_{\mathbb R^d}\big\{(\bu+\bt/2)^{\otimes 2p}\otimes (\bu-\bt/2)^{\otimes 2q}\big\} \phi_{(2\bH)^{-1}}(\bu)\,\diff\bu\\
    &=\int_{\mathbb R^d}\big[\{(2\bH)^{-1/2}\bz+\bt/2\}^{\otimes 2p}\otimes \{(2\bH)^{-1/2}\bz-\bt/2\}^{\otimes 2q}\big] \phi(\bz)\,\diff\bz\\
    &=2^{-(p+q)}(\bH^{-1/2})^{\otimes 2p+2q}\int_{\mathbb R^d}\big\{(\bz+\bv)^{\otimes 2p}\otimes (\bz-\bv)^{\otimes 2q}\big\} \phi(\bz)\,\diff\bz
\end{align*}
where $\bv=(2\bH)^{1/2}\bt/2=2^{-1/2}\bH^{1/2}\bt$. Therefore,
\begin{align*}
    \varphi_g(\bt)&=(-1/2)^{p+q}|\bH|^{-1}\phi_{2\bH^{-1}}(\bt)(\vec^\top\bI_d)^{\otimes p+q}\int_{\mathbb R^d}\big\{(\bz+\bv)^{\otimes 2p}\otimes (\bz-\bv)^{\otimes 2q}\big\} \phi(\bz)\,\diff\bz\\
    &=(-1/2)^{p+q}|\bH|^{-1}\phi_{2\bH^{-1}}(\bt)\int_{\mathbb R^d}\|\bz+\bv\|^{2p}\|\bz-\bv\|^{2q} \phi(\bz)\,\diff\bz.
\end{align*}
Note that the integral in the previous equation equals $\mathbb E(\|\bZ+\bv\|^{2p}\|\bZ-\bv\|^{2q})$ for a $d$-variate standard normal random vector $\bZ$. Writing $\|\bZ\pm\bv\|^2=\|\bZ\|^2+\|\bv\|^2\pm2\bv^\top\bZ$ and expanding, we find that
\begin{align*}
    \|\bZ+\bv\|^{2p}&\|\bZ-\bv\|^{2q}\\&=\sum_{k=0}^{p+q}\sum_{\ell=0}^{p+q-k}2^kb_{k,\ell, p,q}\|\bZ\|^{2(p+q-k-\ell)}\|\bv\|^{2\ell}(\bv^\top\bZ)^k\\
    &=\sum_{k=0}^{p+q}\sum_{\ell=0}^{p+q-k}2^kb_{k,\ell, p,q}\|\bv\|^{2\ell}(\bv^\top)^{\otimes k}\{(\vec^\top\bI_d)^{\otimes p+q-k-\ell}\otimes\bI_{d^k}\}\bZ^{\otimes 2p+2q-k-2\ell}
\end{align*}
where $b_{k,\ell, p,q}=\binom{p+q-k}{\ell}\sum_{j=0}^k(-1)^j\binom{p}{k-j}\binom{q}{j}$, with the usual convention that $\binom{a}{b}=0$ if $b<0$ or $b>a$. Next, we use the formulas for the vector moments of normal random vectors, given in \cite{Hol88}, which read $\mathbb E(\bZ^{\otimes m})={\bf 0}$ if $m$ is odd and $\mathbb E(\bZ^{\otimes 2m})={\rm OF}(2m)\S_{d,2m}(\vec\bI_d)^{\otimes m}$, so that
\begin{align*}
    \mathbb E(\|\bZ+\bv\|^{2p}\|\bZ-\bv\|^{2q})
    &=\sum_{k=0}^{\lfloor (p+q)/2\rfloor}\sum_{\ell=0}^{p+q-2k}4^kb_{2k,\ell, p,q}\|\bv\|^{2\ell}(\bv^\top)^{\otimes 2k}\{(\vec^\top\bI_d)^{\otimes p+q-2k-\ell}\otimes\bI_{d^{2k}}\}\\
    &\quad\times{\rm OF}(2p+2q-2k-2\ell)\S_{d,2p+2q-2k-2\ell}(\vec\bI_d)^{\otimes p+q-k-\ell}\\
    &=\sum_{k=0}^{\lfloor (p+q)/2\rfloor}\sum_{\ell=0}^{p+q-2k}4^kb_{2k,\ell, p,q}\|\bv\|^{2\ell}(\bv^\top)^{\otimes 2k}\\
    &\quad\times{\rm OF}(2p+2q-2k-2\ell)\tilde a_{d,p+q-2k-\ell,k}\S_{d,2k}(\vec\bI_d)^{\otimes k}\\
    &=\sum_{k=0}^{\lfloor (p+q)/2\rfloor}\sum_{\ell=0}^{p+q-2k}4^kb_{2k,\ell, p,q}{\rm OF}(2k)a_{d,p+q-2k-\ell,k}\|\bv\|^{2k+2\ell}\\
    &=\sum_{m=0}^{p+q}\bigg\{\sum_{k=0}^{\min\{m,p+q-m\}}4^kb_{2k,m-k, p,q}a_{1,k,0}a_{d,p+q-m-k,k}\bigg\}\|\bv\|^{2m},
\end{align*}
where we used Lemma \ref{lem:moments} for the second equality, the fact that $\tilde a_{d,p,q}=a_{d,p,q}{\rm OF}(2q)/{\rm OF}(2p+2q)$ for the third one, and the change of summation indices $m=k+\ell$ for the fourth one, noting that ${\rm OF}(2k)=a_{1,k,0}$. Then, writing $\phi_{2\bH^{-1}}(\bt)=\phi_{(\bH/2)^{-1}}(\bt)=(4\pi)^{-d/2}|\bH|^{1/2}\varphi_{\phi_{\bH/2}}(\bt)$, and taking into account that
    \begin{align*}
        \|\bv\|^{2m}\varphi_{\phi_{\bH/2}}(\bt)
        =2^{-m}(\bt^\top\bH\bt)^{m}\varphi_{\phi_{\bH/2}}(\bt)
        &=2^{-m}(\vec^\top\bH)^{\otimes m}\bt^{\otimes 2m}\varphi_{\phi_{\bH/2}}(\bt)\\
        &=(-2)^{-m}(\vec^\top\bH)^{\otimes m}\varphi_{\D^{\otimes 2m}\phi_{\bH/2}}(\bt),
    \end{align*}
it follows that
$\displaystyle  g(\bx)=(4\pi)^{-d/2}|\bH|^{-1/2}\sum_{m=0}^{p+q}A_{m,p,q}(\vec^\top\bH)^{\otimes m}\D^{\otimes 2m}\phi_{\bH/2}(\bx)$,
where
\[A_{m,p,q}=(-1/2)^{m+p+q}\sum_{k=0}^{\min\{m,p+q-m\}}4^kb_{2k,m-k, p,q}a_{1,k,0}a_{d,p+q-m-k,k}. \qedhere \]
\end{proof}

For the proof of Theorem \ref{thm:MSE0} recall that
$\nu_{r}(\mat A)={\rm OF}(2r)(\vec^\top\mat A)^{\otimes r}\S_{d,2r}(\vec\bI_d)^{\otimes r},$ as shown in \citet{Hol96b}.

\begin{proof}[Proof of Theorem \ref{thm:MSE0}]
    From the definition of $G_{2r}$, for $K=G_{2r}$ and $f=\phi$ we have
    $K_\bH*f(\bx)=\sum_{j=0}^{r-1}\frac{(-1)^j}{j!2^j}(\vec^\top\bH)^{\otimes j}\D^{\otimes 2j}\phi_{\bH+\bI_d}(\bx).$ Hence, using \eqref{eq:D2p_phi0} we obtain
    \begin{align*}
        K_\bH*f({\bf 0})&=\sum_{j=0}^{r-1}\frac{(-1)^j}{j!2^j}(\vec^\top\bH)^{\otimes j}\D^{\otimes 2j}\phi_{\bH+\bI_d}({\bf 0})\\
        &=(2\pi)^{-d/2}|\bH+\bI_d|^{-1/2}\sum_{j=0}^{r-1}\frac{1}{j!2^j}{\rm OF}(2j)(\vec^\top\bH)^{\otimes j}\S_{d,2j}\big\{\vec\,(\bH+\bI_d)^{-1}\big\}^{\otimes j}\\
        &=(2\pi)^{-d/2}|\bH+\bI_d|^{-1/2}\sum_{j=0}^{r-1}\frac{1}{j!2^j}{\rm OF}(2j)(\vec^\top\bH)^{\otimes j}\{(\bH+\bI_d)^{-1/2}\}^{\otimes 2j}\\
        &\quad\times\S_{d,2j}(\vec\bI_d)^{\otimes j}\\
        &=(2\pi)^{-d/2}|\bH+\bI_d|^{-1/2}\sum_{j=0}^{r-1}\frac{1}{j!2^j}{\rm OF}(2j)\\
        &\quad\times\big[\vec^\top\{(\bH+\bI_d)^{-1/2}\bH(\bH+\bI_d)^{-1/2}\}\big]^{\otimes j}\S_{d,2j}(\vec\bI_d)^{\otimes j}\\
         &=(2\pi)^{-d/2}|\bH+\bI_d|^{-1/2}\sum_{j=0}^{r-1}\frac{1}{j!2^j}\nu_j\big\{(\bH+\bI_d)^{-1/2}\bH(\bH+\bI_d)^{-1/2}\big\}.
    \end{align*}
    Finally, note that $\bB=(\bH+\bI_d)^{-1}$ commutes with $\bH$, so that $\bB^{1/2}\bH\bB^{1/2}=\bB\bH$, and hence $\nu_j(\bB^{1/2}\bH\bB^{1/2})=\nu_j(\bB\bH)$.

    For the second part, note that for $K=G_{2r}$ we have $$K_\bH(\bx)^2=\sum_{p,q=0}^{r-1}\frac{(-1)^{p+q}}{p!q!2^{p+q}}(\vec^\top\bH)^{\otimes p+q}\big\{\D^{\otimes 2p}\phi_{\bH}(\bx)\otimes\D^{\otimes 2q}\phi_{\bH}(\bx)\big\}.$$
    Using Lemma \ref{lem:gf},
    \begin{align*}
        \{(K_\bH)^2*f\}(\bx)&=(4\pi)^{-d/2}|\bH|^{-1/2}\sum_{p,q=0}^{r-1}\frac{(-1)^{p+q}}{p!q!2^{p+q}}\sum_{m=0}^{p+q}A_{m,p,q}(\vec^\top\bH)^{\otimes m}\D^{\otimes 2m}\phi_{\bH/2+\bI_d}(\bx).
    \end{align*}
    Then, taking into account \eqref{eq:D2p_phi0} we obtain
    \begin{align*}
        \{(K_\bH)^2*f\}({\bf 0})&=(2\pi)^{-d}|\bH|^{-1/2}|\bH+2\bI_d|^{-1/2}\sum_{p,q=0}^{r-1}\frac{(-1)^{p+q}}{p!q!2^{p+q}}\sum_{m=0}^{p+q}(-1)^mA_{m,p,q}\\
        &\quad\times{\rm OF}(2m)(\vec^\top\bH)^{\otimes m}\S_{d,2m}\{\vec(\bH/2+\bI_d)^{-1}\}^{\otimes m}\\
        &=(2\pi)^{-d}|\bH|^{-1/2}|\bH+2\bI_d|^{-1/2}\sum_{p,q=0}^{r-1}\frac{(-1)^{p+q}}{p!q!}\sum_{m=0}^{p+q}\frac{(-1)^mA_{m,p,q}}{2^{p+q-m}}\\
        &\quad\times\nu_m\big\{(\bH+2\bI_d)^{-1/2}\bH(\bH+2\bI_d)^{-1/2}\big\}\\
         &=(2\pi)^{-d}|\bH|^{-1/2}|\bH+2\bI_d|^{-1/2}\sum_{p,q=0}^{r-1}\frac{(-1)^{p+q}}{p!q!}\sum_{m=0}^{p+q}\frac{(-1)^mA_{m,p,q}}{2^{p+q-m}}\\
        &\quad\times\nu_m\big\{(\bH+2\bI_d)^{-1}\bH\big\},
    \end{align*}
    the last two equalities due to a similar reasoning as for the first part.
\end{proof}

\subsection{Explicit ISE formula for a normal mixture density}

Theorem~\ref{thm:ise} provides an exact, integration-free formula for the ISE of the higher-order Gaussian-based kernel density estimator when the sample is drawn from a Gaussian mixture density.

\begin{theorem}\label{thm:ise}
    Let $f(\bx)=\sum_{\ell=1}^Lw_\ell\phi_{\bSigma_\ell}(\bx-\bmu_\ell)$ and  $K=G_{2r}$. For a random sample $\bX_1,\dots,\bX_n$ drawn from $f$, the ISE of the kernel density estimator is
\begin{align*}
{\rm ISE}\lbrace \hat{f}(\cdot;\bH) \rbrace
&=n^{-2}\sum_{i,j=1}^n\sum_{p,q=0}^{r-1}\frac{(-1)^{p+q}}{p!q!2^{p+q}}
	(\vec^\top\bH)^{\otimes p+q}
	\D^{\otimes 2p+2q}\phi_{2\bH}(\bX_i-\bX_j)\\
&\quad-2n^{-1}\sum_{i=1}^n\sum_{\ell=1}^L\sum_{p=0}^{r-1}w_\ell\frac{(-1)^p}{p!2^p}(\vec^\top\bH)^{\otimes p}\D^{\otimes 2p}\phi_{\bH+\bSigma_\ell}(\bX_i-\bmu_\ell)\\
&\quad+\sum_{\ell,\ell'=1}^Lw_\ell w_{\ell'}\phi_{\bSigma_\ell+\bSigma_{\ell'}}(\bmu_\ell-\bmu_{\ell'}).
    \end{align*}
\end{theorem}

\begin{proof}[Proof of Theorem \ref{thm:ise}]
    Consider the normal mixture density $f(\bx)=\sum_{\ell=1}^Lw_\ell\phi_{\bSigma_\ell}(\bx-\bmu_\ell)$ and the $(2r)$th order Gaussian kernel $G_{2r}(\bx)=\sum_{p=0}^{r-1}\frac{(-1)^p}{p!2^p}(\vec^\top\bI_d)^{\otimes p}\D^{\otimes 2p}\phi(\bx)$. The ISE comprises three terms. To begin with,
    \begin{align*}
        \int_{\mathbb R^d}f(\bx)^2\,\diff\bx&=\sum_{\ell,\ell'=1}^Lw_\ell w_{\ell'}\int_{\mathbb R^d}\phi_{\bSigma_\ell}(\bx-\bmu_\ell)\phi_{\bSigma_{\ell'}}(\bx-\bmu_{\ell'})\,\diff\bx\\
        &=\sum_{\ell,\ell'=1}^Lw_\ell w_{\ell'}\phi_{\bSigma_\ell+\bSigma_{\ell'}}(\bmu_\ell-\bmu_{\ell'}),
    \end{align*}
    where Equation (A.2) in \cite{WJ93} was used in the second line.

Then, we also have
\begin{align*}
	\int_{\mathbb R^d}\hat f&(\bx;\bH)f(\bx)\,\diff\bx\\&=n^{-1}\sum_{i=1}^n\sum_{\ell=1}^L\sum_{p=0}^{r-1}w_\ell\frac{(-1)^p}{p!2^p}(\vec^\top\bH)^{\otimes p}\int_{\mathbb R^d} \D^{\otimes 2p}\phi_{\bH}(\bx-\bX_i)\phi_{\bSigma_\ell}(\bx-\bmu_\ell)\,\diff\bx\\
    &=n^{-1}\sum_{i=1}^n\sum_{\ell=1}^L\sum_{p=0}^{r-1}w_\ell\frac{(-1)^p}{p!2^p}(\vec^\top\bH)^{\otimes p}\D^{\otimes 2p}\phi_{\bH+\bSigma_\ell}(\bX_i-\bmu_\ell),
\end{align*}
where we used Equation (5.32) in \cite{CD18} for the second equality.
Finally,
\begin{align*}
	\int_{\mathbb R^d}\hat f&(\bx;\bH)^2\,\diff\bx\\
    &=n^{-2}\sum_{i,j=1}^nG_{2r,\bH}*G_{2r,\bH}(\bX_i-\bX_j)\\
	&=n^{-2}\sum_{i,j=1}^n\sum_{p,q=0}^{r-1}\frac{(-1)^{p+q}}{p!q!2^{p+q}}\{(\vec^\top\bH)^{\otimes p}\D^{\otimes 2p}\phi_\bH\}*\{(\vec^\top\bH)^{\otimes q}\D^{\otimes 2q}\phi_\bH\}(\bX_i-\bX_j)\\
	&=n^{-2}\sum_{i,j=1}^n\sum_{p,q=0}^{r-1}\frac{(-1)^{p+q}}{p!q!2^{p+q}}
	(\vec^\top\bH)^{\otimes p+q}
	\D^{\otimes 2p+2q}\phi_{2\bH}(\bX_i-\bX_j). \qedhere
\end{align*}
\end{proof}

\section{Kernels of order four and six}\label{sec:K4K6}

Let $K_2$ be a spherically symmetric kernel of order 2 with scalar moments $m_j=m_j(K_2)$. The four constructions of Section \ref{sec:jack} lead to the following kernels of orders 4 and 6.

\begin{itemize}
    \item Polynomial multiples (Theorem \ref{thm:poly-mult}):
    \begin{align*}
	K_4(\bx)&=\dfrac{1}{m_4-m_2^2}(m_4-m_2\,\bx^\top\bx)K_2(\bx),\\
	K_6(\bx)&=\dfrac{1}{|{\mathbf M}_3|}\{(m_4m_8-m_6^2)-(m_2m_8-m_4m_6)\bx^\top\bx+(m_2m_6-m_4^2)(\bx^\top\bx)^2\}K_2(\bx),
\end{align*}
where $|{\mathbf M}_3|=(m_4-m_2^2)m_8-(m_6-m_2m_4)m_6+(m_2m_6-m_4^2)m_4$.

    \item Derivatives (Theorem \ref{thm:deriv}):
    \begin{align*}
	K_4(\bx)&=K_2(\bx)-\frac12\bmu_2(K_2)^\top \D^{\otimes 2}K_2(\bx),\\
	K_6(\bx)&=K_2(\bx)-\frac12\bmu_2(K_2)^\top \D^{\otimes 2}K_2(\bx)+\frac{1}{24}\{6\bmu_2(K_2)^{\otimes 2}-\bmu_4(K_2)\}^\top\D^{\otimes 4}K_2(\bx).
\end{align*}

    \item Polynomial multiples of derivatives (Theorem \ref{thm:iter-deriv}):
    \begin{align*}
	K_4(\bx)&=\frac{1}{2}\big\{(d+2)K_2(\bx)+\bx^\top \D K_2(\bx)\big\},\\
	K_6(\bx)&=\frac{1}{8}\big\{(d+2)(d+4)K_2(\bx)+(2d+7)\bx^\top \D K_2(\bx)+(\bx^{\otimes 2})^\top\D^{\otimes 2}K_2(\bx)\big\}.
\end{align*}

    \item Twicing (Theorem \ref{thm:twicing}):
    \begin{align*}
	K_4(\bx)&=2K_2(\bx)-K_2*K_2(\bx),\\
	K_6(\bx)&=3K_2(\bx)-3K_2*K_2(\bx)+K_2*K_2*K_2(\bx).
\end{align*}

\end{itemize}

\section{Optimal choice of Gaussian-based kernels}\label{sec:amise}

We can use Theorem~\ref{thm:normal} to compare the performance of the kernel estimators based on $G_k$ and $\widetilde G_k$. For $r=1$ we have $G_2=\widetilde G_2=\phi$, and the AMISE expression reduces to that in Theorem 6 in \cite{CDW11}. For $r\geq 2$, in view of $D_r$, the asymptotic bias of the kernel estimator based on $\widetilde G_{k}$ is always greater than that using $G_{k}$.
On the other hand, we verified numerically that $C_{d,r,s}$, and hence the asymptotic variance, is greater for $G_k$. Therefore, to find which of the two Gaussian-based higher-order kernels is better, it is necessary to examine their minimum AMISE values.

Let $R_{d,r,s}$ be the ratio between the minimum AMISE using $\widetilde G_{k}$ and $G_{k}$ from Theorem~\ref{thm:normal}. Table \ref{tab:Rdrs} shows the ratios $R_{d,r,s}$ for density ($s=0$), gradient ($s=1$) and Hessian ($s=2$) estimation, along different dimensions $d$. In all the scenarios here considered, the derivative-based kernel $G_{k}$ always achieved lower AMISE than the twicing kernel $\widetilde G_{k}$. These results allow us to conclude that the derivative-based  Gaussian kernel is preferable to the twicing-based one. This justifies our focus on the former in Section~\ref{sec:curse}.

\begin{table}[!ht]
\centering
\begin{tabular}{lllllll}
\toprule
& \multicolumn{2}{c}{$s=0$} & \multicolumn{2}{c}{$s=1$} & \multicolumn{2}{c}{$s=2$} \\
\cmidrule(lr){2-3} \cmidrule(lr){4-5} \cmidrule(lr){6-7}
& $r=2$ & $r=3$ & $r=2$ & $r=3$ & $r=2$ & $r=3$  \\ \midrule
$d=1$ & 1.014 & 1.029 & 1.047 & 1.097 & 1.084 & 1.177 \\
$d=2$ & 1.030 & 1.061 & 1.065 & 1.135 & 1.103 & 1.220 \\
$d=3$ & 1.047 & 1.097 & 1.084 & 1.177 & 1.124 & 1.266 \\
\bottomrule
\end{tabular}
\caption{Ratios $R_{d,r,s}$ of minimal AMISE of $\widetilde{G}_{2r}$ and $G_{2r
}$, for dimension $d=1, 2, 3$, kernel half-order $r=2, 3$, and density derivative order $s=0, 1, 2$.}
    \label{tab:Rdrs}
\end{table}

\section{Additional numerical results}\label{sec:numerical}

\subsection{Equivalent sample sizes for the root coefficient of variation}

The equivalent sample sizes reported in Section \ref{sec:curse} are based on the RRMSE for the estimation of the standard Gaussian density at the origin as the measure of accuracy. As recalled in that section, \cite{SW91} note that other alternative discrepancy measures lead to the same conclusions
and advocate the pointwise root coefficient of variation as the measure of accuracy ${\rm RCV}(d)={\rm Var}^{1/2}\{\hat f({\bf 0};\bH_{\bf0})\}\big/\mathbb E\{\hat f({\bf 0};\bH_{\bf0})\}$, where  $\bH_{\bf 0}$ is the bandwidth matrix that minimizes the mean squared error ${\rm MSE}_{\bf 0}(\bH)$. This has a clear interpretation as a noise-to-signal ratio \citep[][Section 7.2.1]{S15}. In terms of RCV the equivalent sample sizes are shown in Table \ref{tab:rcv}.

\begin{table}[!ht]
    \centering
    \begin{tabular*}{\textwidth}{@{\extracolsep{\fill}}crrrrrrrr@{}}
        \toprule
         Kernel   & $d=1$ & $d=2$ & $d=3$ & $d=4$ & $d=5$ & $d=6$ & $d=7$ & $d=8$ \\ \midrule
         $G_2$    & 50 & 284 & 1\,131 & 4\,317 & 16\,874 & 68\,576 & 289\,951 & 1\,271\,376\\
         $G_{2d}$ & 50 & 142 &  305 &  592 &  1\,090 &   1\,949 &      3\,423 &   5\,943\\
        \bottomrule
    \end{tabular*}
    \caption{Equivalent RCV sample sizes $n_0(d)$ as a function of the dimension $d$ for kernel estimators of the standard Gaussian density at the origin. The first row corresponds to a kernel estimator of order $k=2$, and the second row corresponds to a higher-order kernel estimator of order $k=2d$.}
    \label{tab:rcv}
\end{table}

\subsection{Simulation results for the normal mixture scenario}

\begin{figure}[!ht]
\centering
\includegraphics[width=\textwidth]{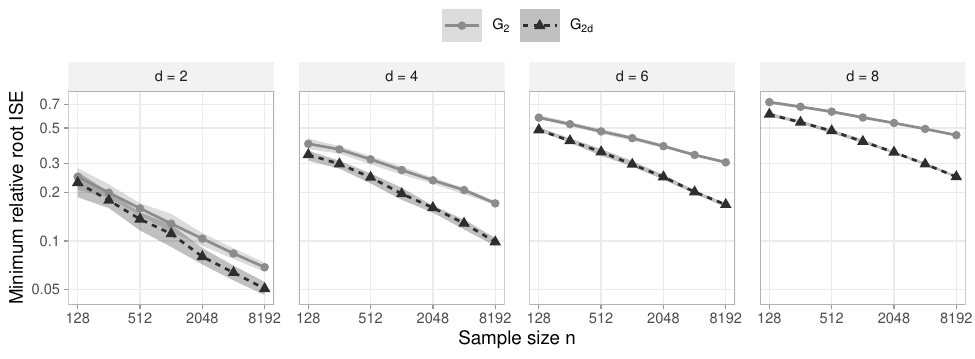}
\includegraphics[width=\textwidth]{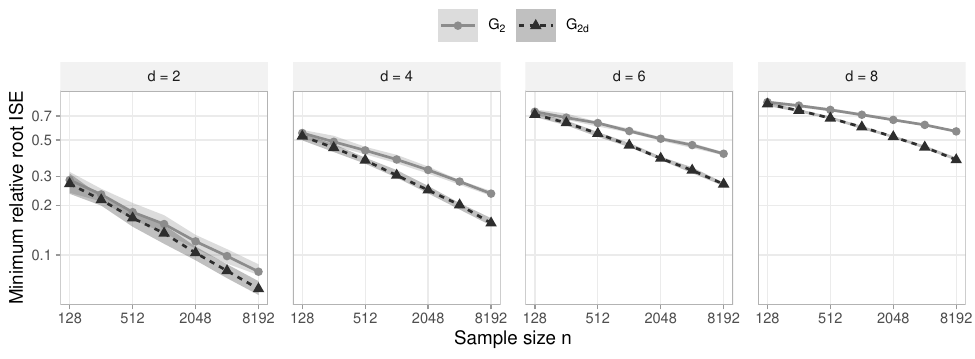}
\caption{Minimum relative root integrated squared error of kernel density estimates of the bimodal (top) and kurtotic (bottom) normal mixtures, as in Figure~\ref{fig:isenorm}, with 50 samples for each combination of $d$ and $n$.}\label{fig:isemix}
\end{figure}

Besides the standard normal density of Section~\ref{sec:curse}, we considered the bimodal mixture $\frac12N(0,\bI_d)+\frac12N(3\be_1,\bI_d)$ and the kurtotic mixture $\frac23N(0,\bI_d)+\frac13N(0,\bI_d/9)$, with 50 samples for each combination of $d\in\{2,4,6,8\}$ and $n\in\{128,256,\dots,8192\}$. Figure \ref{fig:isemix} shows the results. As for the normal density in Figure~\ref{fig:isenorm}, $G_{2d}$ is more accurate than $G_2$ in every case, and its advantage grows with $n$ and with $d$. The gains are smaller for the kurtotic mixture, whose narrow component has large derivatives of high order, which inflate the bias of every kernel.

{\renewcommand{\refname}{Supplementary references}
\bibliographystyle{apalike}

}

\end{document}